\documentclass[a4paper,fleqn]{cas-sc}

\usepackage{lineno}
\newcommand*\patchAmsMathEnvironmentForLineno[1]{
  \expandafter\let\csname old#1\expandafter\endcsname\csname #1\endcsname
  \expandafter\let\csname oldend#1\expandafter\endcsname\csname end#1\endcsname
  \renewenvironment{#1}
     {\linenomath\csname old#1\endcsname}
     {\csname oldend#1\endcsname\endlinenomath}}
\newcommand*\patchBothAmsMathEnvironmentsForLineno[1]{
  \patchAmsMathEnvironmentForLineno{#1}
  \patchAmsMathEnvironmentForLineno{#1*}}
\AtBeginDocument{
\patchBothAmsMathEnvironmentsForLineno{equation}
\patchBothAmsMathEnvironmentsForLineno{align}
\patchBothAmsMathEnvironmentsForLineno{flalign}
\patchBothAmsMathEnvironmentsForLineno{alignat}
\patchBothAmsMathEnvironmentsForLineno{gather}
\patchBothAmsMathEnvironmentsForLineno{multline}
}

\usepackage[authoryear,longnamesfirst]{natbib}
\usepackage{physics}
\usepackage[version=4]{mhchem}
\usepackage{ulem}
\usepackage{threeparttable}

\def\tsc#1{\csdef{#1}{\textsc{\lowercase{#1}}\xspace}}
\tsc{WGM}
\tsc{QE}

\begin{document}
\let\WriteBookmarks\relax
\def\floatpagepagefraction{1}
\def\textpagefraction{.001}

\shorttitle{Efficient CO Production by Micrometeoroid Impacts}  

\shortauthors{Ochiai, Hyodo, Ida, Shoji}  

\title[mode = title]{Efficient CO Production by Micrometeoroid Impacts on Saturn’s Rings}
\author[1]{Yoko Ochiai}[orcid=0009-0007-9894-3590]
\ead{ochiai@elsi.jp}
\affiliation[1]{organization={Earth-Life Science Institute, Institute of Science Tokyo},
            addressline={2-12-1 Ookayama}, 
            city={Meguro-ku, Tokyo},
            citysep={}, 
            postcode={152-8550}, 
            country={Japan}}
\author[1,2,3,4]{Ryuki Hyodo}[orcid=0000-0003-4590-0988]
\ead{ryuki.h0525@gmail.com}
\affiliation[2]{organization={Universit\'{e} Paris Cit\'{e}, Institut de Physique du Globe de Paris, CNRS},
            addressline={F-75005 Paris},
            country={France}}
\affiliation[3]{organization={Graduate School of Artificial Intelligence and Science, Rikkyo University},
            addressline={Tokyo},
            citysep={},
            postcode={171-8501}, 
            country={Japan}}
\affiliation[4]{SpaceData Inc.}
\author[1]{Shigeru Ida}
\ead{ida@elsi.jp}
\author[5]{Daigo Shoji}
\ead{shoji.daigo@eps.s.u-tokyo.ac.jp}
\affiliation[5]{organization={Department of Earth and Planetary Science, The University of Tokyo},
            addressline={7-3-1 Hongo}, 
            city={Bunkyo-ku, Tokyo},
            citysep={},
            postcode={113-0033}, 
            country={Japan}}
\begin{abstract}
Hypervelocity impacts of micrometeoroids onto Saturn’s rings generate high-temperature, high-pressure vapor plumes.
Although these plumes undergo chemical evolution during rapid expansion, the resulting chemical species remain largely unexplored.
In this study, we apply the chemical reaction simulation model developed in our previous work to reproduce the chemical processes occurring within vapor plumes produced by micrometeoroid impacts onto ring particles. The model employs a Monte Carlo approach: at each step, one reaction is selected from all possible candidates according to probabilities weighted by their reaction rates. This method enables forward exploration of reaction pathways without predefining a reaction network.
We consider the impact of a 10-$\mu$m micrometeoroid with IDP composition striking a ring particle at 30 km/s, and focus on gas-phase reactions among carbon, hydrogen, oxygen, and nitrogen after impact. 
Four distinct temperature–pressure evolution profiles are adopted for the expanding vapor plume. For each profile, three different mixing ratios between target-derived vapor and impactor-derived vapor are examined.
The results show that the dominant final chemical species in the vapor plumes are H radicals, CO, \ce{H2}, and \ce{H2O}.
To explain these compositional characteristics, we examine how cooling and decompression of the plume reduce reaction rates, leading to reaction quenching. Our analysis indicates that quenching occurs at $T\simeq4000\, \rm K$, consistent with the simulated final composition that retains high-temperature equilibrium products.
Furthermore, the results show that, due to high-temperature quenching, most carbon atoms ultimately end up in CO. 
Under some conditions, significant amounts of carbon-bearing molecules containing two or more carbon atoms, including acetylene, are also produced.
These findings suggest that micrometeoroid impacts on Saturn's rings may supply CO to Saturn's ring atmosphere, potentially affecting Saturn's atmosphere, while other carbon-bearing products, which account for a smaller fraction of the impactor's carbon budget, may adsorb onto ring particles and contribute to the formation of complex carbonaceous material in the rings through subsequent chemical processing.
\end{abstract}








\maketitle


\section{Introduction}\label{sec:introduction}
Impact events between bodies of various sizes are ubiquitous throughout the Solar System.
Hypervelocity impacts vaporize both the impactor and the target material, forming a vapor plume containing elements such as carbon (C), nitrogen (N), oxygen (O), and hydrogen (H) \citep[e.g.,][]{Sugita2003-qb, Sugita2003-hu}.
In the early stage of the formation of an impact vapor plume, chemistry within the plume is characterized by thermodynamic equilibrium due to extremely high temperatures and pressures. 
As the plume expands and cools, chemical reactions in the vapor plume are eventually quenched as the vapor plume cools since chemical reaction rates strongly depend on the temperature \citep{Ishimaru2010-di}.
Previous experimental studies have demonstrated that impact chemistry can lead to the formation of biomolecules such as amino acids and nucleobases \citep[e.g.,][]{Martins2013-pz, Furukawa2015-xx, Takeuchi2020-yr}.

To better understand the chemical reactions occurring within expanding vapor plumes, our previous study, \citet{Ochiai2025} focused on asteroidal impacts on the early Earth at velocities of $10\, \rm km/s$ and simulated the chemical evolution within the impact vapor plumes. 
The simulations employed a modified version of our previously developed reaction model for UV-driven photochemical reactions on icy dust surfaces \citep{Takehara2022-si, Ochiai2024}, adapted to reproduce chemistry under high-temperature gas-phase conditions.
\citet{Ochiai2025} found that the vapor compositions quench at $T \sim 1000\,\mathrm{K}$ for the asteroidal impacts, and that the final compositions contain non-negligible fractions of complex organic molecules, including precursors for biomolecules. 

In Saturn's rings, micrometer-sized meteoroids (micrometeoroids) collide with ring particles at hypervelocities of approximately 30 km/s or higher \citep{Kempf2023-xb}. Such impacts play an important role in ring evolution by driving material transport through the formation and recondensation of impact vapor plumes \citep{Hyodo2025-fu} and the production of particulate ejecta \citep{Durisen2023-kk}.
\citet{Hyodo2025-fu} demonstrated that micrometeoroid impacts at 30 km/s lead to complete vaporization of the impactors, generating vapor plumes with peak temperatures exceeding $10^4\,\mathrm{K}$ and pressures above $10^2\,\mathrm{GPa}$. They also showed that, as the vapor expands adiabatically and cools, \ce{H2O} vapor originating from the ring particles remains in the gas phase, whereas silicate components originating from the micrometeoroids condense. Most of the \ce{SiO2} condensates are subsequently lost from the rings through interactions with Saturn's magnetic field, whereas only a small fraction ($\lesssim1\%$) reaccretes onto ring particles.
More recently, \citet{Hyodo2026-it} used iSALE-3D simulations accounting for the porosities of both the impactor and target to constrain the initial $T$--$P$ conditions of impact-generated vapor, because both micrometeoroids and ring particles can be highly porous \citep[e.g.,][]{Flynn1994-ad, Guttler2019-ic, Zhang2017-cp}. They showed that the impactor material is still efficiently vaporized over a wide range of impactor and target porosities.

Recent analyses of Cassini measurements have provided evidence consistent with micrometeoroid-impact-induced chemical processing and material transport.
\citet{Linti2024-ii} analyzed the silicate fraction of mineral dust grains infalling from the rings into Saturn's atmosphere near the equatorial plane and found that they are significantly depleted in Fe relative to interplanetary dust particles (IDPs). 
\citet{Linti2025-zr} further reported a similar Fe depletion in silicate grains infalling at high latitudes, suggesting a common origin with the equatorial infalling grains. 
To explain this Fe depletion, they proposed that micrometeoroid impacts onto ring particles may extract Fe from impacting IDPs through the formation of iron oxides in water-rich impact vapor plumes. 
They also found that ejection velocities of $\gtrsim30\,\mathrm{km/s}$ are required to reproduce the observed grain distribution extending from the rings to high latitudes, further supporting rapidly expanding impact vapor plumes as a possible source of these grains.

In contrast to refractory silicate components, volatile components (i.e., species composed of C, N, O, and H) vaporized from the micrometeoroids are expected to remain in the gas phase in the same manner as \ce{H2O} vapor and undergo chemical reactions during plume expansion. 
Organic synthesis, analogous to that found in our previous study of vapor plumes generated by asteroidal impacts, may therefore occur in micrometeoroid impact vapor.  
However, the smaller sizes and higher impact velocities of micrometeoroids in Saturn's rings, compared with the asteroidal impacts considered in our previous study \citep{Ochiai2025}, result in different cooling timescales and thermodynamic conditions of the vapor plume that may alter its chemistry. 
The chemical evolution of volatile species in micrometeoroid impact vapor plumes on Saturn's rings therefore remains poorly understood.

In this study, we apply the Monte Carlo chemical reaction simulation in \citet{Ochiai2025} to the expanding vapor plume generated by micrometeoroid impacts onto Saturn's ring particles, aiming to investigate the chemical evolution and potential organic synthesis occurring within Saturn’s ring system.
We assume impacts of $10 \, \mu \rm m$ non-icy IDPs with an impact velocity of 30 km/s to an ice particle in the rings.
Simulations are performed for the generated impact vapor plume, with initial conditions of $T > 10^4 \, \rm K$ and $P > 10^2 \, \rm GPa$, by modifying the simulation settings used for the asteroid impact case in \citet{Ochiai2025}.
Differences in key parameters, such as peak temperature, pressure, and cooling timescale of the vapor plumes, lead to distinct quenching processes between the micrometeoroid and asteroid impacts.
Thus, we also investigate the quenching mechanism, which determines the final composition of the vapor plume.

Our results show that the final composition of impact vapor plumes is CO-rich and contains molecules and radicals with two or more carbon atoms that may serve as precursors to more complex organic species. Furthermore, our analysis of the quench temperature and pressure indicates that the extremely rapid cooling associated with micrometeoroid impacts causes chemical reactions in the vapor plume to quench at very high temperatures, thereby preserving CO and radical species. These impact-generated CO molecules are expected to accumulate above the rings and contribute to Saturn's ring atmosphere. Once ionized, the resulting \ce{CO+} ions may precipitate into Saturn's high-latitude atmosphere as ring rain and potentially affect its atmospheric composition. In contrast, other carbon-bearing vapor products may adsorb onto ring particles upon reimpact and, through subsequent surface reactions, contribute to the complex carbonaceous material in the rings.



In \Secref{Method}, we explain the chemical reaction simulation model used in this study and the conditions for micrometeoroid impacts to Saturn's ring particle.
In \Secref{Result}, we show the compositional evolution of the impact vapor plume and how it depends on the $T$-$P$ evolution of the vapor and the mixing ratio between the vapor from the micrometeorite and from the ring particle.
In \Secref{sec:Discussion}, we discuss the fate of micrometeoroid impact products after ejection, including their contributions to the ring atmosphere, ring rain, and carbonaceous material of the rings, as well as the possible connection between impact-generated species and the chemical composition of the equatorial inflow.
In \Secref{Summary}, we summarize our results.

\section{Method} \label{Method}
\subsection{Chemical reaction simulation model} \label{sec:simulation_model}

In this study, we apply the chemical reaction simulation model developed by \citet{Ochiai2025} to an expanding impact vapor plume produced by micrometeoroid impacts onto Saturn’s ring particles.
A brief overview of the model is given below; for detailed descriptions, see \citet{Ochiai2025}.

The model treats chemical reactions within a set of molecules using a Monte Carlo method.
The simulation proceeds through a series of reaction steps, each consisting of the following elementary processes: (i) listing all possible reaction candidates, (ii) calculating their reaction rates, and (iii) randomly selecting the next reaction according to probabilities weighted by the reaction rates.
In this model, each reaction step represents a chemical reaction in which two bonds---either within a molecule or between molecules---are broken and new bonds are formed.
Reactions involving radicals are also incorporated, including radical formation (e.g., \ce{H2 -> 2H.}), radical–radical reactions (e.g., \ce{2H. -> H2}), and radical–nonradical reactions (e.g., \ce{CH4 + OH. -> CH3. + H2O}).

The reaction rate, $r$, which serves as the probability weight for reaction selection in the Monte Carlo simulation, is expressed as follows.
For a unimolecular reaction, $\rm A \longrightarrow $ product(s), including radical formation reactions, the rate is given by $r_1 = k_1 \rm \, [A]$, and for a bimolecular reaction, $\rm A + B \longrightarrow$ product(s), the rate is $r_2 = k_2 \rm \, [A][B]$, where $k_1$ and $k_2$ are the rate constants, and [A] and [B] are the reactant concentrations.

In this study, the rate constants are calculated using the Eyring equation:
\begin{align} 
    & k_1=\frac{\kappa k_{\rm B} T}{h} \exp\left(-\frac{\Delta^\ddag G^{\circ}(T)}{RT}\right) \hspace{1cm} 
    \text{(unimolecular reaction)}, \label{eq:Eyring1} \\
    & k_2=\frac{\kappa k_{\rm B} T}{h}  \frac{RT}{P^{\circ}}  \exp\left(-\frac{\Delta^\ddag G^{\circ}(T)}{RT}\right) \hspace{0.5cm} \text{(bimolecular reaction)},
\label{eq:Eyring2} 
\end{align}
where $\kappa$ is the transmission coefficient (assumed to be 1), $h$ is the Planck constant, $k_{\rm B}$ is the Boltzmann constant, $P^{\circ}$ is the standard pressure ($P^{\circ} = 1 \, \rm bar$ in this study), $R$ is the gas constant, $T$ is the temperature.
The standard Gibbs energy of activation, $\Delta^\ddag G^{\circ}(T)$, is the Gibbs energy difference between the reactant(s) and the activated transition state complex $C^\ddag$, each at the standard state (pure gas at a standard pressure):
\begin{equation}
\Delta^\ddag G^{\circ} = \left\{
\begin{array}{ll}
G_{C^\ddag}^{\circ} - G_A^{\circ} & \ \ \ \text{(unimolecular reaction)}, \\
G_{C^\ddag}^{\circ} - (G_A^{\circ} + G_B^{\circ}) & \ \ \ \text{(bimolecular reaction)}.
\end{array}
\right.
\label{eq:DeltaG}
\end{equation}
The quantities $\exp\left(-\Delta^\ddag G^{\circ}/RT\right)$ in Eq.~(\ref{eq:Eyring1}) and $(1/P^{\circ})\exp\left(-\Delta^\ddag G^{\circ}/RT\right)$ in Eq.~(\ref{eq:Eyring2}), derived using the upper and lower forms of Eq.~(\ref{eq:DeltaG}), respectively, are independent of the value of the standard pressure.
Thus, the rate constant $k$ depends only on temperature and not on pressure.

At each reaction step, the rate for every reaction is obtained by multiplying Eqs.~\eqref{eq:Eyring1} and \eqref{eq:Eyring2} by the corresponding reactant concentrations, [A] or [A][B].
The reactant concentrations are calculated from the ideal gas equation of state using the temperature and pressure at each step (see \citealt{Ochiai2025} for details).
Consequently, the temperature–pressure conditions of the expanding vapor plume are reflected in both $k$ (which depends on $T$) and the concentrations (which depend on both $T$ and $P$).

The standard Gibbs energy of activation, $\Delta^\ddag G^\circ(T)$, is approximated using the linear relationship between $\Delta^\ddag G^\circ(T)$ and the standard reaction Gibbs energy, $\Delta_r G^\circ(T)$, which has been demonstrated for various reactions by quantum chemical calculations \citep[e.g.,][]{Salamone2021-aq, Yang2024-dg}:
\begin{equation}
    \Delta^\ddag G^\circ(T) = \alpha \Delta_r G^\circ(T) + \beta = \alpha \left(\Delta_r H^\circ(T) - T \Delta_r S^\circ(T)\right) + \beta.
\label{eq:LFER}
\end{equation}
Here, $\Delta_r H^\circ(T)$ is the standard reaction enthalpy, $\Delta_r S^\circ(T)$ is the standard reaction entropy, and $\alpha$ and $\beta$ are constants that depend on the reaction type.
The standard reaction enthalpy is calculated based on bond energies.
Since the enthalpy of an ideal gas is independent of pressure, the enthalpy of each molecule is estimated as the sum of the bond energies of all individual bonds within the molecule, and the difference between the total enthalpies of the products and reactants is taken as $\Delta_r H^\circ$.
In this study, the temperature dependence of enthalpy is neglected, and empirically obtained bond energy values in \cite{Sanderson} are used for all temperatures.
The standard reaction entropy is derived from the approximate standard entropies of the reactant(s) and product(s)
\footnote{
The standard entropy of a molecule is approximated by considering only its translational motion \citep{Atkins}:
\begin{align}
    \frac{S^\circ(T)}{R} \simeq \ \frac{3}{2} \ln \left(\frac{M}{1\, \rm amu}\right) - \ln \left(\frac{P^\circ}{1 \, \rm bar}\right) + \frac{5}{2}\ln \left(\frac{T}{298 \, \rm K}\right) + 13,
\label{eq:entropy_std}
\end{align}
where $M$ is the molecular mass.
Since the second to fourth terms cancel out in reactions that do not involve a change in the number of molecules, $|\Delta_r S^\circ|$ tends to be small for such reactions.
In other words, $\Delta_r S^\circ$ has a significant effect in reactions where the number of molecules changes.
}.
We assume $\alpha =0.5$ and $\beta=300\, \rm kJ/mol$ in Eq.~\eqref{eq:LFER}, following \citet{Ochiai2025}
\footnote{
Although $\alpha$ and $\beta$ depend on the reaction type, a general prescription for determining them for a given reaction has not yet been established. We adopt $\alpha=0.5$ so that the difference between the Gibbs activation energies of the forward and reverse reactions, $\Delta \Delta^\ddag G^{\circ}$, equals the reaction Gibbs energy, $\Delta_r G^\circ$. We adopt $\beta=300 \,\rm kJ/mol$ because calculations performed with this value under the same conditions as those of \citet{Ishimaru2010-di}, who used a rate-equation approach, showed good agreement with their results. See Appendix A of \citet{Ochiai2025} for further details.
}. 

By repeating the reaction steps, sequential evolution of the molecular composition is obtained.
In this approach, reaction pathways are not predefined; that is, the model explores reaction pathways forwardly without imposing any constraints on the potential products. 
Consequently, it can account for the formation pathways of complex organic molecules that are difficult to account for using conventional kinetic models based on predefined reaction networks.
Furthermore, by employing Eqs.~(\ref{eq:Eyring1}), (\ref{eq:Eyring2}), and (\ref{eq:LFER}) to calculate reaction rates, this model avoids computationally expensive quantum chemical calculations, thereby greatly accelerating the simulations. 
This allows comprehensive parameter surveys and the tracking of global reaction sequences.

To obtain statistically reliable results, the reaction sequences are generated under identical conditions using different random-number seeds.
Each simulation in this study comprised $10^3$ iterations of the reaction sequence.

The elapsed time of the chemical reactions is obtained by accumulating the time increments of individual reaction steps.
The time increment for each step is calculated based on the reaction rates of the candidate reactions at that step (see \citealt{Ochiai2025} for details).
Since the $T$ and $P$ in the impact vapor plume vary over time (\Secref{sec:impact_condition}), the input $T$ and $P$ for the reaction rate calculations are also updated as a function of the elapsed time.
In this study, the input $T$ and $P$ are updated every time the temperature changes by 5\% (Section~\ref{sec:impact_condition}).
By updating the $T$–$P$ values according to those of the vapor plume, the chemical reaction simulations are carried out under conditions consistent with the evolving environment of the vapor plume.
Further details on the coupling method between the chemical reaction calculations and the $T$--$P$ evolution are provided in \cite{Ochiai2025}.

\subsection{Impact condition and expansion process} \label{sec:impact_condition}

\begin{table}
    \centering
    \begin{tabular}{cccc}
    \hline
    & $T_0$ & $P_0$ & $\gamma$ \\
    \hline \hline
    (a)      & $6.07 \times 10^4\, \rm K$  & $961\, \rm GPa$    & $1.2$    \\
    (b)      & $6.07 \times 10^4\, \rm K$  & $961\, \rm GPa$   & $1.3$    \\
    (c)      & $2.52 \times 10^4\, \rm K$  & $327\, \rm GPa$   & $1.2$    \\
    (d)      & $2.52 \times 10^4\, \rm K$  & $327\, \rm GPa$   & $1.3$    \\
    \hline
    \end{tabular}
    \caption{Combinations of initial temperature ($T_0$), initial pressure ($P_0$), and adiabatic index ($\gamma$), tested in this study. Each condition specifies the $T$--$P$ evolution path of the impact vapor plume.}  \label{table:TP_condition}
\end{table}

\begin{figure}
\centering
\includegraphics[width=0.4\linewidth]{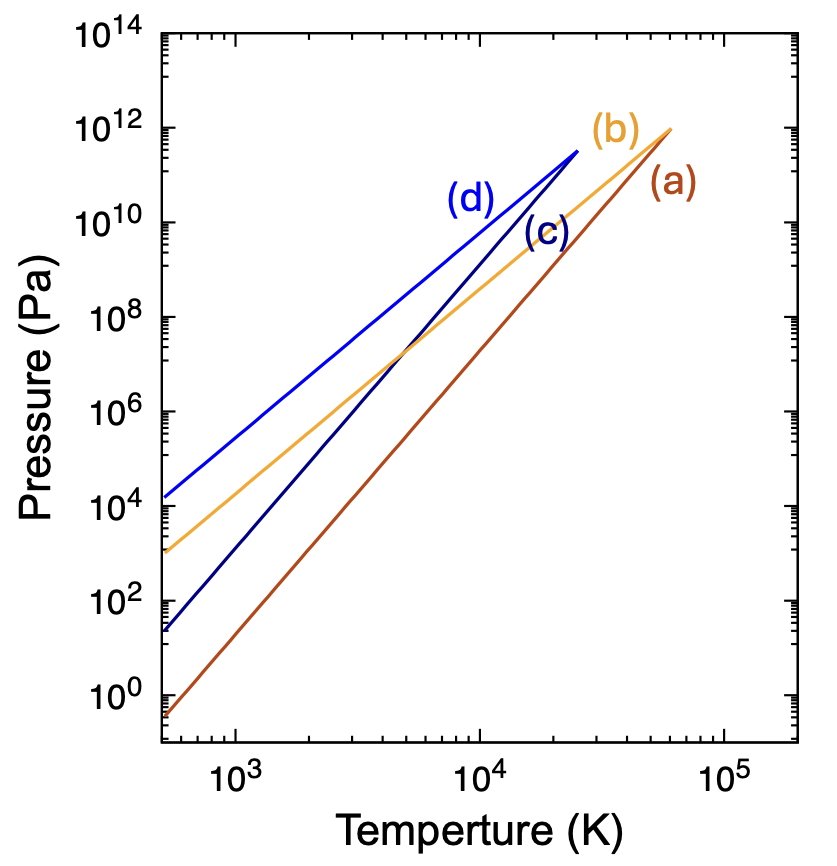}
\caption{\label{fig:TPrelation}
Relation between temperature and pressure corresponding to the conditions of the vapor listed in Table~\ref{table:TP_condition}.}
\end{figure} 

We focus on hypervelocity impacts of micrometeoroids onto Saturn’s ring particles.
An impact velocity of 30 km/s and a micrometeoroid diameter of $10\, \mu$m are assumed, consistent with the velocity and size distributions of micrometeoroids in the Saturnian system as estimated from Cassini data \citep{Kempf2023-xb}.
\cite{Hyodo2025-fu} investigated the $T$--$P$ evolution of vapor plumes generated by micrometeoroid impacts on Saturn's ring particles using three-dimensional smoothed particle hydrodynamics (SPH) simulations.
They assumed that the micrometeoroids consist of \ce{SiO2} and the ring particles of \ce{H2O}, both with zero porosity, and separately examined the post-shock evolution of \ce{SiO2} and \ce{H2O} vapor using the relevant equations of state---\ce{SiO2} M-ANEOS and the five-phase \ce{H2O} EOS, respectively.
They reported that a 30 km/s impact produces peak temperature and pressure of $(T,\ P) = (6.07 \times 10^4\ \mathrm{K},\ 961\ \mathrm{GPa})$ in the \ce{SiO2} case, and $(T,\ P) = (2.52 \times 10^4\ \mathrm{K},\ 327\ \mathrm{GPa})$ in the \ce{H2O} case.
We adopt these two sets of peak $T$–$P$ values as the initial temperature ($T_0$) and pressure ($P_0$) of the impact vapor plume.
The effects of higher impact velocities and porosity on the results are addressed in Section~\ref{sec:CO_production}.

In this study, the impact vapor plume is modeled as a gas sphere that expands isotropically from the impact point.
Initially, the gas sphere is defined as an isobaric core with a radius equal to that of the impactor ($r_{\rm imp} = 5\, \mu \mathrm{m}$).
The expansion of the vapor plume into a vacuum is initially accelerated by the pressure gradient and quickly reaches a constant velocity.
The average velocity of the vapor mass after acceleration is given by \citep{Zeldovich1967-ki}:
\begin{equation}
v_{\rm exp} = \sqrt{2 E_0} \simeq 14 \, \mathrm{km\, s^{-1}}  \sqrt{E_0/(103\, \rm MJ \, kg^{-1})},
\label{eq:v_expansion}
\end{equation}
where $E_0$ is the initial specific energy.
Using $E_0 = 103\, \rm MJ/kg$, obtained from an SPH simulation of a 30 km/s impact between \ce{SiO2} materials \citep{Hyodo2025-fu}, we adopt a constant radial expansion velocity of 14 km/s in this study.
The SPH simulation results show good agreement with the analytical estimate given by Eq.~\eqref{eq:v_expansion} \citep{Hyodo2025-fu}.
Such high-speed collisions and subsequent expansion are further supported by analyses of Cassini observations of the infalling silicate grains \citep{Linti2025-zr}.

Assuming adiabatic expansion of an ideal gas, the relationship between the radius $r$ and $T$ of an impact vapor plume is given by
$\tilde{r} \simeq \tilde{T}^{\,-1/[3(\gamma -1)]}$,
where $\tilde{r} = r/r_{\rm imp}$, $\tilde{T} = T/T_0$, and $\gamma$ is the adiabatic index.
The normalized radial velocity is expressed as
\begin{equation}
\frac{d\tilde{r}}{dt} = \frac{v_{\rm exp}}{r_{\rm imp}} = 2.8 \times 10^{9} \, \mathrm{s^{-1}}\left( \frac{v_{\rm exp}}{14\, \rm km\, s^{-1}} \right) \left( \frac{r_{\rm imp}}{5\, \rm \mu m} \right)^{-1},
\label{eq:dr/dt}
\end{equation}
and the rate of temperature change is given by:
\begin{equation}
\frac{d\tilde{T}}{dt} \simeq -2.8 \times 10^{9} \, \mathrm{s^{-1}}\left( \frac{v_{\rm exp}}{14\, \rm km\, s^{-1}} \right) \left( \frac{r_{\rm imp}}{5\, \rm \mu m} \right)^{-1} \cdot 3(\gamma -1) \tilde{T}^{\frac{1}{3(\gamma -1)} + 1}.
\label{eq:dT/dt}
\end{equation}
The cooling timescale over which the temperature decreases by 5\% is then calculated as
\begin{equation}
t_{\rm cool} = \left| \frac{0.05 \tilde{T}}{d\tilde{T}/dt} \right| 
= 6.0 \times 10^{-12}\, \mathrm{s}\, \frac{1}{\gamma -1} \left( \frac{v_{\rm exp}}{14\, \rm km\, s^{-1}} \right)^{-1} \left( \frac{r_{\rm imp}}{5\, \rm \mu m} \right) \tilde{T}^{-\frac{1}{3(\gamma -1)}}.
\label{eq:t_cool}
\end{equation}

Following the method of \cite{Ochiai2025}, $T$ is reduced by 5\% each time the cumulative reaction time in the chemical reaction calculation exceeds $t_{\rm cool}$, as defined above.
At each temperature update, $P$ is also recalculated based on the $T$--$P$ relationship in adiabatic change: $\tilde{P} = \tilde{T}^{\,\gamma/(\gamma -1)}$, where $\tilde{P} = P/P_0$.

Here, we adopt $\gamma = 1.2$ and $1.3$, which are approximate values for \ce{H2O} vapor and \ce{SiO2} vapor, respectively, based on \cite{Hyodo2025-fu}.
The combinations of initial $T$, $P$ and $\gamma$ used in this study are summarized in Table~\ref{table:TP_condition}, and the corresponding $T$--$P$ evolution paths for each combination are shown in Fig.~\ref{fig:TPrelation}.

\subsection{Initial composition of the impact vapor plume} \label{sec:chem_comp}

In this study, the chemical composition of micrometeoroids is based on that of chondritic porous interplanetary dust particles (CP IDPs), which are primitive, anhydrous IDPs. The ring particles are assumed to consist of pure \ce{H2O} ice.
Since our current chemical reaction model accounts only for reactions among C, N, O, and H, we do not simulate reactions involving other refractory elements present in IDPs, such as Si, Fe, and Mg.

After impact, the vaporized silicates begin to recondense as the vapor plume cools \citep{Hyodo2025-fu}. We assume that the refractory components fully recondense with their original elemental ratios, leaving a residual gas with the same elemental ratios as the volatile component of the original IDP.
Chemical equilibrium calculations for ordinary chondrites, which, like CP IDPs, contain olivine and pyroxene as their major silicate minerals, have shown that these minerals are among the dominant condensed phases over a wide range of temperatures and pressures, including temperatures up to $1200\,\mathrm{K}$ and pressures up to $80\,\mathrm{bar}$ \citep{Schaefer2007-eg}. Although these calculations do not account for condensation kinetics, their results may support our assumption regarding the recondensation of refractory components.
We adopt the elemental composition of the organic component of IDPs to represent this residual gas. \citet{Flynn2008-hy} and \citet{Chan2020-is} reported elemental ratios of C : N : O = 10 : 1 : 5 and H : C = 11 : 10, respectively, for organic material in CP IDPs. We therefore adopt C : N : O : H = 10 : 1 : 5 : 11 as the elemental composition of the micrometeoroid-derived vapor.

\cite{Hyodo2025-fu} estimated that a 30 km/s impact vaporizes an amount of icy target material equivalent to 1.15 times the impactor mass. However, it remains unclear how efficiently the target-derived and impactor-derived vapors mix during cooling, and to what extent target-derived \ce{H2O} vapor affects reactions within the C–N–O–H-bearing vapor originating from the impactor. We therefore consider three mixing ratios between target-derived \ce{H2O} vapor and impactor-derived vapor with the IDP composition, as listed in Table~\ref{table:mixing_ratio}.
The atomic compositions (i.e., the atoms constituting the molecular set used in the simulations) of the vapor plumes corresponding to each mixing ratio are also shown in Table~\ref{table:mixing_ratio}.
To reduce the computational cost, the atomic composition for Mixing Ratio 3 (MR3) is modified by increasing the nitrogen fraction; this modification does not significantly affect the simulation results in this study.
We also confirmed that, under the same atomic composition, the choice of initial molecular and radical species had little effect on the simulation results.
This is because the vapor rapidly reaches chemical equilibrium due to the initially high $T$ and $P$.
Therefore, we define the initial composition of the vapor plume based solely on atomic composition.

In reality, the vaporized refractory elements may recondense into minerals or metals different from their original forms due to the high-temperature, high-pressure conditions following the impact.
Additionally, chemical reactions with \ce{H2O} vapor originating from the ring particle may further alter the composition of the condensed phases.
Although such processes could significantly influence the gas-phase composition, they are not yet fully understood.
We expect that examining multiple vapor compositions (Table \ref{table:mixing_ratio}) could help account for the uncertainties in the gas-phase composition associated with refractory chemistry, although the mixing ratio is the explicit parameter in this study.

\begin{table}
    \centering
    \begin{tabular}{crrl}
    \hline
    & \multicolumn{2}{c}{Mixing ratio (MR)} \\
    \cline{2-3}
    No.    & Micrometeoroid & Ring particle & Atomic composition\\
    \hline \hline 
    1      & 100\%   & 0\%    & C:N:O:H=10:1:5:11\\
    2      & 56\%   & 44\%    & C:N:O:H=10:1:25:51\\
    3      & 20\%   & 80\%    & C:N:O:H=6:1:33:66\\
    \hline
    \end{tabular}
    \caption{
    Mixing ratios (in mass percent) between vapor derived from the micrometeoroid and the ring particle tested in this study.
    We note that the micrometeoroid vapor considered here does not represent the vapor of the bulk body, but rather the residual vapor left after the recondensation of minerals, as our simulations include only the chemical reactions among C, N, O, and H. The composition of the ring particle is assumed to be \ce{H2O}.
    }
    \label{table:mixing_ratio}
\end{table}

\section{Results}\label{Result}

In this study, we test twelve conditions derived from four types of $T$–$P$ profiles (Table~\ref{table:TP_condition}) and three \ce{H2O} mixing ratios (Table~\ref{table:mixing_ratio}), as described in \Secref{Method}.
For each condition, we investigate the evolution of molecular composition and the distribution of carbon atoms among different carbon-bearing species in the impact vapor plume.

\subsection{Quenching mechanism of chemical reactions}
\label{sec:quench}
In an adiabatically expanding system, such as an impact vapor plume, the reaction rates of chemical reactions decrease due to cooling and decompression. 
As a result, the reactions eventually cease, or become quenched. 
To identify the key features of the compositional evolution in impact vapor plumes and the controlling factors, it is essential to understand the quenching mechanism of chemical reactions that operates within the plume. 
We first describe how chemical reactions in the impact vapor plume are quenched and quantify the conditions under which quenching occurs.

Here, we focus on a bimolecular reaction, $\rm A + B \longrightarrow$ product(s), to examine the conditions under which a chemical reaction is quenched in such a system.
Although the reaction rates in our Monte Carlo simulation are calculated using Eqs.~(\ref{eq:Eyring1}) and ~(\ref{eq:Eyring2}) based on transition state theory (TST), we employ collision theory here to describe the quenching mechanism in a simplified manner.
Accordingly, in the following discussion, the reaction rates are expressed in terms of collision theory rather than TST.
The rate equation derived from collision theory is equivalent to that obtained from TST when considering reactions between two structureless molecules \citep{Atkins}.
Under our approximation of the Gibbs energy of activation (Eq.~\ref{eq:LFER}), the two formulations do not exactly coincide; however, the discrepancy has a negligible effect on the quench temperature estimated below.
Consequently, the reaction rate for the bimolecular reaction is expressed as:
\begin{equation}
    \frac{d[\mathrm{A}]}{dt}=\sigma \sqrt{\frac{8 k_{\mathrm{B}}T}{\pi m_{\rm red}}}N_{\mathrm{A}}[\mathrm{B}][\mathrm{A}] \exp \left(-\frac{E_{\rm a}}{RT}\right).
\label{eq:rxn_rate}
\end{equation}
where $\sigma$ is the collision cross-section, $k_{\mathrm{B}}$ is the Boltzmann constant, $T$ is the temperature, $m_{\rm red}$ is the reduced mass, $N_{\mathrm{A}}$ is the Avogadro constant, $E_{\rm a}$ is the activation energy, and $R$ is the gas constant.

Defining the factors other than the concentration of A in the above rate equation---namely, the rate constant---as $k$
\footnote{
In general, the rate of a second-order reaction is expressed as $k[\mathrm{A}][\mathrm{B}]$; in other words, the rate constant $k$ does not incorporate the concentration of B. 
In this study, however, $k$ is defined to include [B] so that it can be treated as the product of collision frequency and reaction probability.
},
\begin{equation}
    k=\sigma \sqrt{\frac{8 k_{\mathrm{B}}T}{\pi m}} N_{\mathrm{A}}[\mathrm{B}] \exp \left(-\frac{E_{\rm a}}{RT}\right).
\label{eq:k}
\end{equation}
The first term of this equation, $\sigma \sqrt{8 k_{\mathrm{B}}T/\pi m_{\rm red}} \, N_{\mathrm{A}}[\mathrm{B}]$, corresponds to the collision frequency of a particle with B in the system, whereas the second term, $\exp (-E_{\rm a}/RT)$, corresponds to the probability that a colliding pair overcome the activation barrier, i.e., the reaction probability.
We note that although $k$ is referred to as a rate constant in general, it depends on temperature and pressure and varies over time in the present system where $T$ and $P$ constantly change.
In this study, we define the quenching of a chemical reaction as the termination of the reaction caused by cooling and decompression, or specifically by a decrease in $k$.

To quantify the conditions under which quenching occurs, we compare two characteristic timescales at each moment in time: (1) the reaction-progress timescale $\tau_{\rm rxn}$ (the timescale over which the amount of the reactant changes), and (2) the reaction-rate decrease timescale $\tau_{k}$ (the timescale over which the reaction rate decreases due to cooling and decompression).
When $\tau_{\rm rxn}\ll\tau_{k}$, the reaction proceeds rapidly enough that the decrease in reaction rate can be neglected.
Conversely, when $\tau_{\rm rxn} \gg \tau_{k}$, the reaction is effectively terminated because the reaction rate continues to decrease as the reaction progresses.
Therefore, quenching is considered to occur when the relationship transitions from $\tau_{\rm rxn} < \tau_{k}$ to $\tau_{\rm rxn} > \tau_{k}$.

These two timescales, $\tau_{\rm rxn}$ and $\tau_{k}$, are expressed as follows:
\begin{align}
    \tau_{\rm rxn}&=\left|\frac{[\mathrm{A}]}{d[\mathrm{A}]/dt}\right| \nonumber\\
    &\simeq 3.5 \times10^{-16} \, \mathrm{s}
    \left(\frac{\sigma}{0.27\, \rm nm^2 }\right)^{-1}
    \left(\frac{m_{\rm red}}{1.67\times 10^{-24}\, \rm g }\right)^{\frac{1}{2}}
    \left(\frac{P_0}{100\, \rm GPa}\right)^{-1}
    \left(\frac{T_0}{10^4\, \rm K}\right)^{\frac{1}{2}}
    \tilde{T}^{-\frac{\gamma}{\gamma-1}+\frac{1}{2}}
    \exp \left(\frac{E_{\rm a}}{RT}\right),
\label{eq:t_rxn} \\
    \tau_{k}&=\left|\frac{k}{dk/dt}\right| \simeq \left( \frac{\gamma}{\gamma-1}-\frac{1}{2} + \frac{E_{\rm a}}{RT} \right)^{-1} \left|\frac{T}{dT/dt}\right|\nonumber\\
    &\simeq 1.2 \times 10^{-10} \, \mathrm{s} \left( \frac{\gamma}{\gamma-1}-\frac{1}{2} + \frac{E_{\rm a}}{RT} \right)^{-1} 
    \frac{1}{\gamma -1} 
    \left( \frac{v_{\rm exp}}{14\, \rm km/s} \right)^{-1} 
    \left( \frac{r_{\rm imp}}{5\, \rm \mu m} \right) 
    \tilde{T}^{-\frac{1}{3(\gamma -1)}}.
\label{eq:t_k}
\end{align}
The derivations are provided in the Appendix A.
At high temperatures, $\tau_{k}$ asymptotically approaches $\tau_{\rm coll} = \left( \frac{\gamma}{\gamma-1}-\frac{1}{2}\right)^{-1} \left|\frac{T}{dT/dt}\right|$, and at low temperatures, it asymptotically approaches $\tau_{\rm actv}= \left( \frac{E_{\rm a}}{RT} \right)^{-1} \left|\frac{T}{dT/dt}\right|$.
These timescales, $\tau_{\rm coll}$ and $\tau_{\rm actv}$, correspond to the timescales for changes in collision frequency and reaction probability, respectively. 
This indicates that, depending on temperature, the mechanism controlling the variation of $k$ shifts between collision frequency and reaction probability.
At high temperatures, most collisions readily overcome the activation barrier, and the collision frequency can become the rate-limiting factor.
At low temperatures, by contrast, only a small fraction of collisions possess sufficient energy to surmount the activation barrier, making the reaction probability the limiting factor.

\begin{figure}[h]
\centering
\includegraphics[width=0.8\linewidth]{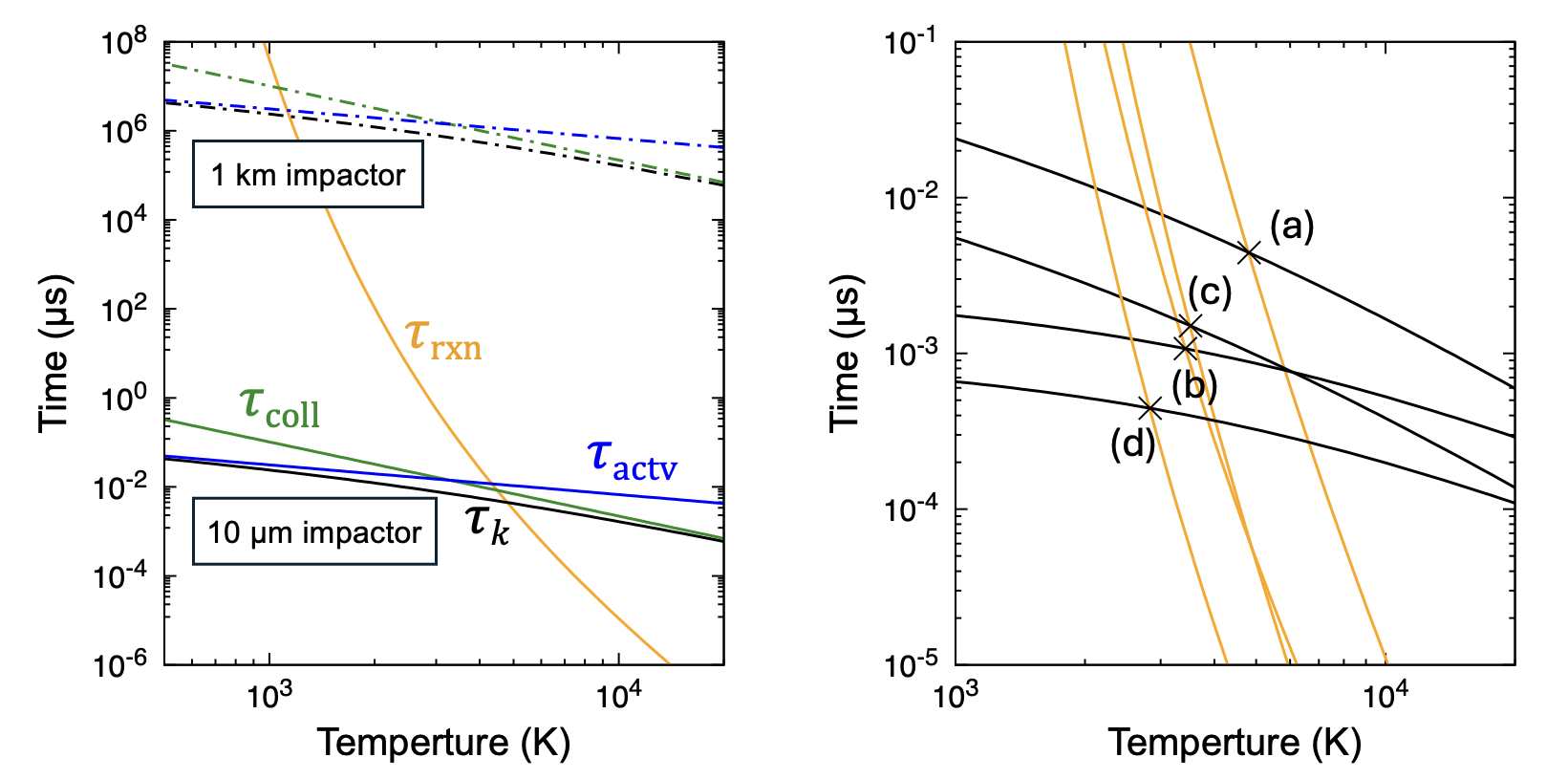}
\caption{
Variations of characteristic timescales during the expansion of an impact vapor plume.
The left panel shows the reaction-progress timescale ($\tau_{\rm rxn}$), the reaction-rate decrease timescale ($\tau_k$), the timescale for the decrease in collision frequency ($\tau_{\rm coll}$), and the timescale for the decrease in reaction probability ($\tau_{\rm actv}$) as functions of temperature for $T$--$P$ path type (a) in Fig.~\ref{fig:TPrelation}.
At high temperatures, $\tau_k$ is governed by $\tau_{\rm coll}$, whereas at low temperatures it is governed by $\tau_{\rm actv}$.
The orange, black, green, and blue solid lines represent $\tau_{\rm rxn}$, $\tau_k$, $\tau_{\rm coll}$, and $\tau_{\rm actv}$, respectively, for an impactor size of $10 \, \mu \rm m$.
Dashed lines indicate the corresponding results for an impactor size of $1\,$km ($\tau_{\rm rxn}$ is independent of impactor size and thus coincides with the solid line). 
The right panel shows $\tau_{\rm rxn}$ and $\tau_{\rm k}$ for a $10\, \mu$m impactor for each $T$--$P$ path type.
An activation energy of 150 kJ/mol is used in these calculations.
}
\label{fig:timescale}
\end{figure}

The left panel of Figure~\ref{fig:timescale} shows the temperature dependence of $\tau_{\rm rxn}$, $\tau_{k}$, $\tau_{\rm coll}$, and $\tau_{\rm actv}$ for Type (a) (Table~\ref{table:TP_condition}).
For the calculations, $E_{\rm a}$ of 150 kJ/mol was assumed.
The impact conditions correspond to an impactor size of $10\, \mu \rm m$ and a vapor-plume expansion velocity of 14 km/s; the initial temperature, pressure, and $\gamma$ values were taken from case (a) in Table~\ref{table:TP_condition}.
For $\sigma$, the value for a hydrogen molecule ($0.27\, \rm nm^2$) was used, and for $m_{\rm red}$, the reduced mass of two hydrogen molecules ($1.67 \times 10^{-24}\, \rm g$) was adopted.
At each temperature, the pressure determined from the adiabatic relation was used.

At high temperatures, $\tau_{\rm rxn}$ is smaller than $\tau_{k}$, indicating that the completion of reaction is sufficiently faster than the variation in $k$.
As the temperature and pressure decrease along the plume expansion, $\tau_{\rm rxn}$ increases drastically, meaning that changes in reactant concentration take longer time. Consequently, the relationship between the two timescales is reversed, leading to quenching of the reaction.

Focusing on $\tau_{k}$, $\tau_{\rm coll}$, and $\tau_{\rm actv}$, $\tau_{k}$ is controlled by $\tau_{\rm actv}$ at low temperatures, where overcoming the activation energy barrier is the rate-limiting step of the reactions.
In contrast, at high temperatures, $\tau_{k}$ is controlled by $\tau_{\rm coll}$, molecules are sufficiently activated and the collision frequency becomes the rate-limiting factor.
The intersection temperature of $\tau_{\rm coll}$ and $\tau_{\rm actv}$, $T_{\rm i}$, is determined solely by the values of $\gamma$ and $E_{\rm a}$:
For $E_{\rm a}=150$ kJ/mol, this temperature is $T_{\rm i}=3300$ K for $\gamma=1.2$ and $T_{\rm i}=4700$ K for $\gamma=1.3$.
Whether quenching occurs at a temperature higher or lower than $T_{\rm i}$ determines the dominant quench mechanism. 
We refer to these mechanisms as the collision-limited type and activation-limited type, respectively.

While $\tau_{\rm rxn}$ is independent of impactor size, both $\tau_{\rm coll}$ and $\tau_{\rm actv}$ depend on it (Eqs.~\ref{eq:t_rxn} and \ref{eq:t_k}).
Thus, when comparing impact conditions that differ only in impactor size, a smaller impactor leads to quenching at higher temperatures where $\tau_{\rm coll}$ is dominant (collision-limited quenching), while a large impactor leads to quenching at lower temperatures where $\tau_{\rm actv}$ is dominant (activation-limited quenching).
This is because, at the same expansion velocity, smaller impactors produce vapor plumes that cool and decompress more rapidly, resulting in smaller values of $\tau_{\rm coll}$ and $\tau_{\rm actv}$.
As shown in the left panel of the Fig.~\ref{fig:timescale}, for a $10\, \mu$m impactor considered in this study, quenching is controlled by nearly comparable contributions from collision-limited and activation-limited mechanisms, whereas for a $1\, $km impactor, quenching is dominated by the activation-limited mechanism. 
The resulting quenching temperature for a $1\rm km$ impactor, $T_{\rm} \simeq 1000\, \rm K$, is consistent with the results in \citet{Ochiai2025}.

In this study, we empirically adopt a representative activation energy of 150 kJ/mol.
This value corresponds to an intermediate between the activation energy of the dominant bimolecular reactions in $T$--$P$ path type (a), which are radical–radical reactions with $\Delta H\simeq - 400\,$kJ/mol, and that of the dominant bimolecular reactions in $T$--$P$ path types (b)–(c), which are non-radical reactions reactions with $\Delta H \simeq 0\, $kJ/mol.
These values of $\Delta H$ correspond to $E_{\rm a} \simeq 100 \, \rm kJ/mol$ and $E_{\rm a} \simeq 300\, \rm kJ/mol$, respectively, based on the relation $E_{\rm a} \simeq \Delta H^{\ddag} = \alpha \, \Delta H + \beta$ where $\alpha \sim 0.5$ and $\beta \sim 300 \, \rm kJ/mol$ (Eq.~(\ref{eq:LFER})). 
Thus, $E_{\rm a}=150\, $kJ/mol is the intermediate value between these two activation energies.
We note that there is no universally applicable ``representative activation energy.''
For simplicity, we use a single value for types (a)–(d); however, in practice, the representative activation energy depends on the dominant species near the quench temperature in each system.
As shown below, the results of our Monte Carlo simulations can be approximately reproduced by an equilibrium calculation using the characteristic quench temperature and pressure estimated with this choice of the representative $E_{\rm a}$.

Consequently, the temperatures, pressures, and times at which chemical quenching occurs for each $T$–$P$ path type---(a), (b), (c), and (d) in Fig.~\ref{fig:TPrelation}---for an impactor size of $10\, \mu$m (right panel of Fig.~\ref{fig:timescale}) are estimated as follows:
\begin{equation}
\begin{array}{llll}
{\rm (a)} & T \simeq 4.8 \times 10^3 \, {\rm  K} \ ; & P \simeq 2.4 \times 10^5 \, {\rm Pa} \ ; & t \simeq 23 \, \rm ns, \\
{\rm (b)} & T \simeq 3.4 \times 10^3 \, {\rm  K} \ ; & P \simeq 3.7 \times 10^6 \, {\rm Pa} \ ; & t \simeq 8.0 \, \rm ns, \\
{\rm (c)} & T \simeq 3.5 \times 10^3 \, {\rm  K} \ ; & P \simeq 2.5 \times 10^6 \,{\rm Pa} \ ; & t \simeq 8.6 \, \rm ns,\\
{\rm (d)} & T \simeq 2.8 \times 10^3 \, {\rm  K} \ ; & P \simeq 2.5 \times 10^7 \, {\rm Pa} \ ; & t \simeq 3.5 \, \rm ns.
\end{array}
\label{eq:quenchTP}
\end{equation}
Here, $t=0$ is defined as the time at which the vapor plume reaches its peak temperature and pressure.
These results indicate that, for micrometeoroid impacts, chemical reactions in the vapor plume quench at high temperatures, thereby preserving a composition dominated by high-temperature products. 
On the basis of these estimated quench temperatures and pressures, we interpret the outcomes of our Monte Carlo simulations in the following subsections.

\subsection{Time evolution of molecular composition}
\label{sec:result_mole}

\begin{figure}[p]
\centering
\includegraphics[width=0.96\linewidth]{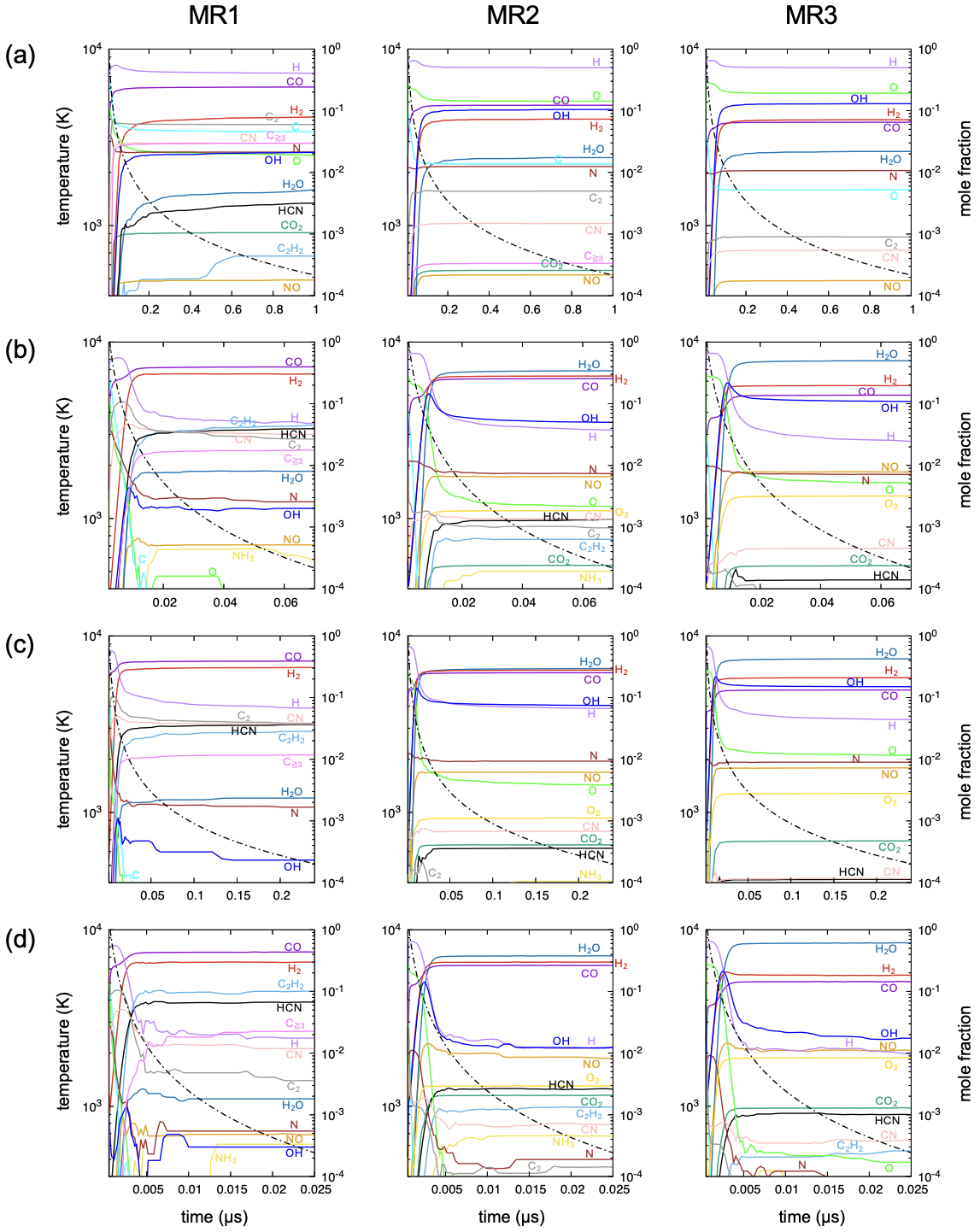}
\caption{
Time evolution of mole fractions of major species (\ce{H2, H2O, O2, CO2, CO, C2H2, HCN, N2, NH3}, H, O, OH, C, \ce{C2}, N, NO, CN, and C$_{n \geqq 3}$; solid lines, the right axis) and temperature (dot-dashed line, the left axis).
The symbol C$_{n \geqq 3}$ denotes molecules or radicals containing three or more carbon atoms.
Panels (a)–(d) correspond to the $T$--$P$ path types of the vapor plume listed in Fig.~\ref{fig:TPrelation}.
``MR1-3'' on the top refer to the mixing ratios defined in Table~\ref{table:mixing_ratio}.
}
\label{fig:mole_frac}
\end{figure}

Figure~\ref{fig:mole_frac} shows the time evolution of molecular composition in the impact vapor plume obtained with the different $T$--$P$ path types (Fig.~\ref{fig:TPrelation}) and vapor mixing ratios (Table.~\ref{table:mixing_ratio}).
These results demonstrate that vapor composition quenches at a few $\times 10^3$ K, which is consistent with the above estimation.
Since the vapor composition basically changes as the thermodynamical equilibrium composition with the temperature in the early phase, the final composition is almost determined by the equilibrium composition at the quench temperature, i.e., independent of the $T$--$P$ evolution path experienced by the vapor up to the quenching.
Due to high quench temperatures, final compositions are mainly composed of simple molecules and radicals such as \ce{CO, H, H2, H2O, O, OH}, but C2 species (\ce{C2H2} and \ce{C2}) and species containing three or more carbon atoms (C$_{n \geqq 3}$) are also abundantly produced under some conditions.

The results also indicate that quench temperatures vary among molecular species.
As shown in Eqs.~\eqref{eq:t_rxn} and \eqref{eq:t_k}, the quench temperature, defined as the point where $\tau_{\rm rxn}=\tau_k$, depends on the activation energy of the reaction and the partial pressure of the other reactant, which is approximated by the total pressure in these equations.
Therefore, in an actual system, where multiple reactions are involved in the formation and decomposition of the species, each species usually exhibit a different quench temperature.
Nonetheless, the final compositions obtained in our simulations reproduce the main products of the equilibrium compositions at the quench temperatures and pressures (assuming $E_{\rm a}=150 \, \rm kJ/mol$), as calculated using FastChem, an equilibrium composition code \citep{FASTCHEM} (Sect.~\ref{sec:Qcomp}).

Focusing on the final dominant components in Fig.~\ref{fig:mole_frac}, the results with $T$--$P$ path type (a) shows a composition dominated by H radicals, independent of the water vapor mixing ratio (MR1, MR2, and MR3).
In contrast, results with the other three types of $T$--$P$ path show CO-\ce{H2} dominant composition when the water vapor mixing ratio is 0\%, and \ce{H2O} becomes dominant species as the water vapor mixing ratio increases.
The reason why only type (a) results in a different trend from the other three is that type (a) has the lowest pressure when compared at the same temperature with the other three types (Fig.~\ref{fig:TPrelation}).
When the pressure of a given gas is reduced while it remains isothermal, the equilibrium state tends toward increasing the number of substances (i.e., in the reaction \ce{AB <=> A + B}, the equilibrium shifts to the right). 
Accordingly, low pressure conditions favor the formation of monatomic species such as H radicals, rather than polyatomic species such as \ce{H2}.

Figure~\ref{fig:mole_frac} also shows that larger water mixing ratio results in the increase of \ce{H2O} and its derived radicals/molecules such as H, O, OH, ad \ce{O2}.
While mole fractions of carbon-bearing and nitrogen-bearing species accordingly decrease, the products does not significantly change depending on the water vapor mixing ratio.
Based on the results from these twelve conditions in Fig.~\ref{fig:mole_frac}, final molecular composition of a vapor plume of a micrometeoroid impact is predicted to end up with (1) \ce{H}-radical dominant vapor, (2) CO and \ce{H2} dominant vapor, or (3) \ce{H2O} dominant vapor.

\subsection{Comparison with equilibrium compositions at estimated quench $T$ and $P$ }
\label{sec:Qcomp}

\begin{figure}[h]
\centering
\includegraphics[width=0.55\linewidth]{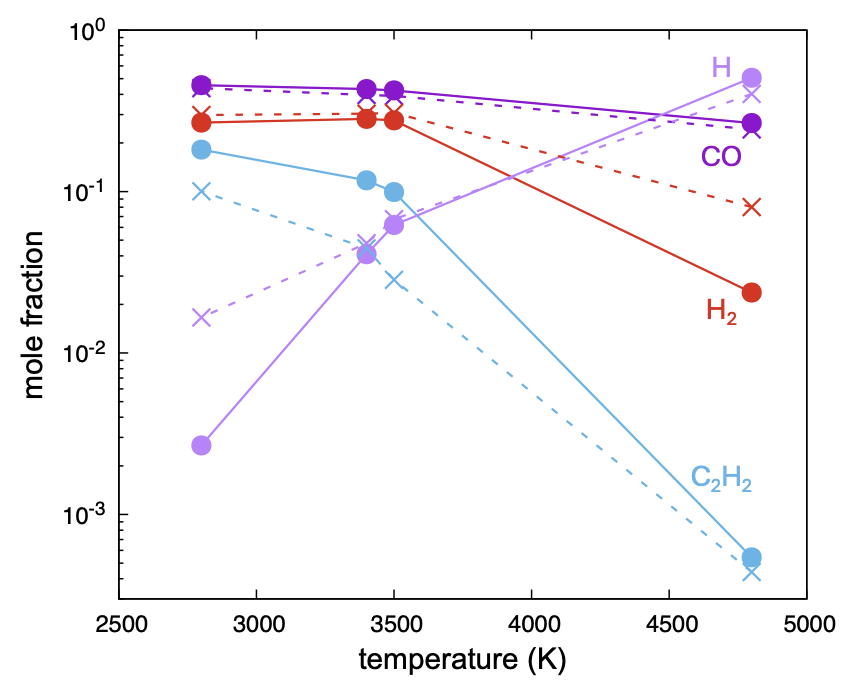}
\caption{
Comparison between the equilibrium compositions at the quench temperature and pressure calculated using FastChem and the quenched compositions in our simulations.
Each point represents the composition at the corresponding quench temperature for each $T$–$P$ path type ((a), (c), (b), and (d), from right to left).
Note that different pressures are used for types (a)–(d).
Solid lines connect the equilibrium compositions calculated using FastChem, whereas dashed lines connect the final compositions (at $T\simeq$500 K) obtained from the Monte Carlo simulations.
}
\label{fig:Qcomp}
\end{figure}

To validate the estimation method for quench temperature and pressure (Sect.~\ref{sec:quench}) and the chemical compositions obtained from our Monte Carlo simulations (Sect.~\ref{sec:result_mole}), we compare our results with those from FastChem, an equilibrium composition code \citep{FASTCHEM}.
In the FastChem calculations, the equilibrium compositions were computed for the atomic composition of MR1 (Table~\ref{table:mixing_ratio}) at the quench temperatures and pressures corresponding to an activation energy of $E_{\rm a}=150\, \rm kJ/mol$ for the four $T$–$P$ path types ((a)–(d) in Fig.~\ref{fig:TPrelation}).
Here, we focus on the mole fractions of four major species: H, CO, \ce{H2}, and \ce{C2H2}.

The circles connected by solid lines in Fig.~\ref{fig:Qcomp} show the equilibrium mole fractions of H, CO, \ce{H2}, and \ce{C2H2}, calculated using FastChem at $T=4800$, 3400, 3500, and 2800 K, corresponding to the estimated quench temperatures for types (a)–(d), respectively (Sect.~\ref{sec:quench}).
Although the results are plotted only as a function of temperature, different pressures, i,e, the corresponding quench pressures, are used for types (a)–(d).
The final mole fractions of these species obtained from our Monte Carlo simulations for MR1 at $T \simeq 500\,\mathrm{K}$ are also plotted at their respective quench temperatures and connected by dashed lines.

Figure~\ref{fig:Qcomp} shows that variations in the major species abundances resulting from different $T$–$P$ evolution pathways can be broadly described by the equilibrium compositions at the corresponding quench temperatures and pressures.
This supports the interpretation that chemical reactions effectively cease at specific temperature–pressure conditions (i.e., the quench temperature and pressure) through the mechanism described above (Sect.~\ref{sec:quench}), after which the composition is largely preserved.

On the other hand, the figure also shows discrepancies of up to a factor of approximately six between the FastChem results and our simulation results for some species.
These discrepancies arise from two main factors: (1) differences in the thermodynamic data adopted in the two models and (2) deviations of the actual final composition from the equilibrium composition at the representative quench $T$–$P$ conditions.

To calculate equilibrium compositions, FastChem uses a predefined list of chemical species together with empirical thermodynamic data, whereas our model estimates Gibbs free energies approximately from enthalpy and entropy (Sect.~\ref{sec:simulation_model}). The enthalpy of each species is estimated from bond energies assigned to individual atomic pairs; for example, a C--C bond energy of 347 kJ/mol is adopted. Entropy is estimated from the translational partition function of each molecule. These approximations can lead to deviations from empirical thermodynamic values because bond energies depend on molecular structure, while entropy includes not only translational but also rotational and vibrational contributions.

Second, in this study, representative quench temperatures and pressures are estimated by considering a specific type of reactions (Sect.~\ref{sec:quench}). In reality, however, different reactions may quench at different times, leading to species-dependent quench $T$–$P$ conditions, as indicated in Fig.~\ref{fig:mole_frac}. Consequently, the final post-quench composition of a vapor plume does not, in principle, correspond exactly to the equilibrium composition at any single $T$–$P$ condition. 

Nevertheless, given that the abundances span approximately three orders of magnitude, the agreement within a factor of $\sim6$ indicates that the equilibrium composition at the quench temperature and pressure provides a useful first-order approximation of the final vapor-plume composition in terms of the major species.

\subsection{Composition of carbon species}\label{sec:result_carbon}

\begin{figure}[p]
\centering
\includegraphics[width=0.93\linewidth]{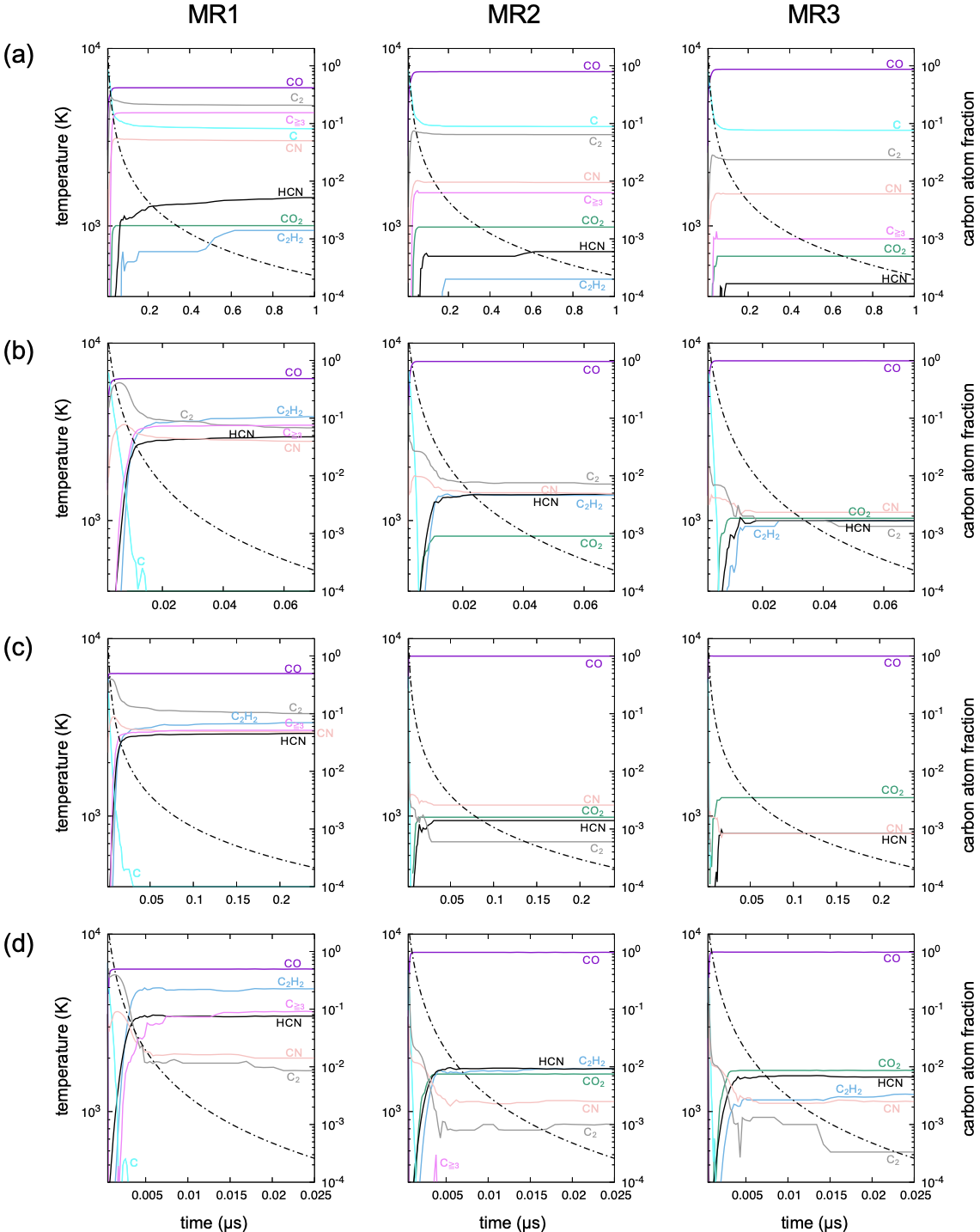}
\caption{
Time evolution of carbon atom distribution.
The calculation conditions are the same as those used in Fig.~\ref{fig:mole_frac}.
}
\label{fig:carbon}
\end{figure} 

\subsubsection{Predominant production of carbon monoxide}
\label{sec:CO_production}
Next, we focus on carbon-bearing species formed in the impact vapor plume. Figure~\ref{fig:carbon} shows how carbon atoms are distributed among the molecules containing carbon. 
Although the major constituents of the vapor plume vary depending on the simulation conditions (Fig.~\ref{fig:mole_frac}), CO is the dominant carbon-bearing species in all cases.
For a given water-vapor mixing ratio, the fraction of carbon atoms incorporated into CO depends only weakly on the $T$--$P$ evolution pathway. For each mixing ratio, the mean and standard deviation of the fraction of carbon atoms present as CO in the final vapor composition, calculated across the four $T$--$P$ evolution pathways (a)--(d), are as follows:
\begin{equation*}
\mathrm{MR1}: 0.474 \pm 0.033, \qquad
\mathrm{MR2}: 0.924 \pm 0.079, \qquad
\mathrm{MR3}: 0.967 \pm 0.050.
\end{equation*}

This characteristic CO-rich composition is important for the formation of a CO ring atmosphere, as discussed in Sect.~\ref{sec:Discussion}. The dominance of CO among the carbon-bearing species is attributed primarily to two factors: (1) the high impact velocity and (2) the small impactor size.

At higher impact velocities, the pressure of the vapor plume becomes lower than that at lower impact velocities when compared at a given temperature, as shown in Fig. 4 of \citet{Hyodo2025-fu}.
At lower pressures, the formation of small molecules such as CO is thermodynamically favored compared to high-pressure conditions.
Previous studies simulating the compositional evolution of impact vapor plumes have also shown that higher impact velocities enhance the production of CO \citep{Ochiai2025, Ishimaru2010-di}.

A smaller impactor leads to more rapid cooling and decompression of the vapor plume, resulting in a higher quench temperature. As explained in Sect.\ref{sec:quench}, when the temperature is well above the quench temperature, chemical equilibrium is rapidly established. As the temperature approaches the quench temperature, reaction rates decrease rapidly and the composition becomes quenched. Thus, although individual reactions may quench at somewhat different temperatures, the final composition is largely controlled by the equilibrium composition near the characteristic quench temperature. \citet{Schaefer2010-an} calculated equilibrium gas compositions for various chondritic materials over $T=300$--$2500$ K and $P=10^{-4}$--$10^{4}$ bar. Their results showed that CO is the dominant carbon-bearing species at temperatures above $\sim2000$ K over a wide range of pressures, whereas species such as graphite, \ce{CO2}, and \ce{CH4} become more important at lower temperatures. Therefore, when quenching occurs at sufficiently high temperatures, CO remains abundant rather than being converted into other carbon-bearing species.


Although not shown in Fig.~\ref{fig:mole_frac}, additional calculations indicate that, under some conditions outside the parameter range considered in this study, atomic carbon rather than CO can become the dominant carbon-bearing species.
Such cases occur when the vapor conditions (i.e., initial temperature, initial pressure, and expansion velocity) derived for \ce{SiO2} impacts at 40 and 50 km/s by \citet{Hyodo2025-fu} are combined with $\gamma=1.2$, $r_{\mathrm{imp}}=5\,\mu\mathrm{m}$, and the elemental composition of MR1. Atomic carbon also becomes dominant when the initial temperature and pressure derived by \citet{Hyodo2026-it} for a 30 km/s impact between \ce{H2O} and dunite, both with porosities of 90\%, are adopted while the other conditions are kept the same ($\gamma=1.2$, $r_{\mathrm{imp}}=5\,\mu\mathrm{m}$, and MR1).
All of these cases produce relatively low-pressure $T$--$P$ trajectories. 
At very low pressures, the formation of diatomic species, including CO, becomes less efficient, favoring monatomic species such as atomic carbon.
However, CO becomes as abundant as or more abundant than atomic carbon when the $T$--$P$ trajectory shifts to higher pressures, for example, by adopting a larger $\gamma$ (e.g., $\gamma=1.3$) or using the initial conditions derived for \ce{H2O} impacts instead of \ce{SiO2} impacts, even at 40 and 50 km/s. 
The water-vapor mixing ratio also affects this trend, with a higher mixing ratio (e.g., MR2) favoring CO formation over atomic carbon.
Moreover, micrometeoroid impacts on Saturn's rings at 40 and 50 km/s are less frequent than those at approximately 30 km/s \citep{Kempf2023-xb}.\footnote{\citet{Kempf2023-xb} showed that most IDPs enter Saturn's Hill sphere with velocities below 20 km/s. Their impact velocity at the main rings ($r\simeq2R_{\rm s}$) is given by $v(2R_{\rm s})=\sqrt{v(r_{\rm H})^2+(25\,\mathrm{km/s})^2}$, where $r_{\rm H}$ is Saturn's Hill radius, $R_{\rm s}$ is Saturn's radius, and the term $(25\,\rm km/s)^2$ represents the velocity increase due to Saturn's gravity. For $v(r_{\rm H})=20\,\mathrm{km/s}$, this corresponds to $v(2R_{\rm s})\simeq32\,\mathrm{km/s}$, indicating that most IDPs impact Saturn's rings at velocities of approximately 30 km/s.}
Thus, although atomic carbon can dominate under a limited set of low-pressure conditions, CO remains comparable to or more abundant than atomic carbon over most of the conditions explored. 
We therefore conclude that the conversion of a large fraction of carbon atoms into CO is a robust characteristic of vapor plumes generated by hypervelocity micrometeoroid impacts on Saturn's rings.

\subsubsection{Formation of potential precursors to organic material}

Figure~\ref{fig:carbon} shows that C2 species, including acetylene (\ce{C2H2}) and \ce{C2} radicals, as well as species containing three or more carbon atoms ($\mathrm{C}_{n\geqq 3}$), can account for a substantial fraction of the total carbon atoms in the quenched composition, reaching up to $\sim30\%$. Their abundances decrease with increasing water-vapor mixing ratio because the vapor becomes more oxidizing, promoting the conversion of carbon into CO and, to a lesser extent, \ce{CO2}.

After release from the vapor plume, these C2 and larger carbon-bearing species are expected to reaccrete onto ring particles and may grow to complex carbonaceous material on the rings. Moreover, their relatively efficient production, together with the dominant formation of CO, suggests that impact-induced chemistry may contribute to some of the compositional characteristics of the equatorial inflow observed by Cassini (Sect.~\ref{sec:Discussion}).


\section{Discussion}\label{sec:Discussion}

\subsection{Transport of impact-generated species and their effects on Saturn's atmosphere}\label{sec:transport}

During the Cassini mission, the Cosmic Dust Analyzer (CDA) measured the compositions of solid particles associated with ring rain, in which material from the rings precipitates into Saturn’s atmosphere, and stream particles, which escape from the Saturnian system at extremely high velocities ($\sim100\, \mathrm{km/s}$). These particles were found to be enriched in silicate material \citep{Hsu2018-wi, Kempf2005-yl}, despite Saturn’s rings being composed predominantly of \ce{H2O} ice. They have been proposed to originate as \ce{SiO2}-rich condensates formed in vapor plumes generated by micrometeoroid impacts onto ring particles and subsequently charged and transported through Saturn’s magnetosphere \citep{Hyodo2025-fu}.

Cassini also detected ionized gas species, including \ce{O2+} and \ce{O+}, about $\sim 10,000\, \rm km$ above the main rings \citep{Tokar2005-mv, Young2005-uc, Waite2005-mn}. A very tenuous neutral atmosphere is expected to exist in the vicinity of Saturn’s rings, consisting primarily of neutral \ce{O2} molecules produced by photolysis of \ce{H2O} ice in ring particles. Owing to their high volatility, these molecules are inefficiently adsorbed onto ring particles upon subsequent collisions and therefore accumulate above the rings, forming ``ring atmosphere.'' The observed ions are thought to form through ionization of these neutral species and to be subsequently transported away from the ring plane \citep{Johnson2006-aj}. Furthermore, \citet{Tseng2010-xc} showed that a fraction of the \ce{O2+} ions can be transported along Saturn’s magnetic field lines, either precipitating into Saturn’s atmosphere or moving outward from the rings.

Our results show that micrometeoroid impacts onto Saturn’s rings generate CO-rich vapor. Because CO is highly volatile and inefficiently retained on icy ring particles, it may form part of the neutral ring atmosphere in a manner analogous to \ce{O2}. Although CDA observations did not directly constrain the composition of gaseous species, once CO is ionized, the resulting \ce{CO+} is expected to be transported along Saturn’s magnetic field lines, either into Saturn’s atmosphere as ring rain or outward from the rings.

Recent ALMA observations have constrained the meridional distribution of CO in Saturn's stratosphere and revealed a marginal enhancement in its number density near $60^{\circ}\mathrm{N}$ \citep{Bardet2026-gd}. In addition, comparisons between the observed atmospheric \ce{CO2}/\ce{H2O} ratio and photochemical models suggest an exogenous supply of species containing C-O bonds, such as CO and \ce{CO2} \citep{Moses2000-fe}. Together, these results may indicate that CO generated by micrometeoroid impacts on Saturn's rings is transported to Saturn's atmosphere and contributes to its chemical composition.

Nevertheless, the column density of impact-generated CO near the main rings is estimated comparable to or a few orders of magnitude lower than that of \ce{O2}, and the number density of \ce{CO+} above the rings is therefore also expected to be comparable to or lower than that of \ce{O2+} (Appendix B). Presumably consistent with this estimate, ion measurements obtained several thousand kilometers above the expected scale height of the neutral ring atmosphere identified \ce{O2+} as the dominant species, whereas \ce{CO+} was not detected \citep{Tokar2005-mv, Waite2005-mn}. Outside the main rings ($4 R_\mathrm{s}<r<11R_\mathrm{s}$), however, the detection of ions with a mass of 28 amu suggests the possible presence of \ce{CO+} \citep{Martens2008-we, Smith2008-uj}. 
Since vapor-plume products are ejected from the rings at very high velocities ($\gtrsim  10\, \mathrm{km/s}$), some are expected to enter highly eccentric bound orbits around Saturn or even escape Saturn's gravitational field. They could travel ballistically far beyond the main rings. This behavior would differ from that of photolysis products, including \ce{O2}, which are released at velocities comparable to the thermal velocities corresponding to the ring temperature \citep{Johnson2006-aj}. Consequently, the high-speed ejection of impact-generated species may increase the \ce{CO+}/\ce{O2+} ratio outside the main rings.
A quantitative understanding of the transport and ultimate fate of vapor-phase products generated by micrometeoroid impacts remains a subject for future work.

\subsection{Potential reaccretion and chemical processing of impact-generated species on ring surfaces}\label{sec:reaccretion}

Most impact-generated molecules ejected from vapor plumes are expected to return to the rings before significant collisions with other gas-phase species, photoionization, or photodissociation occur\footnote{
For vapor-plume products that remain gravitationally bound to Saturn after ejection, the typical timescale for returning to the ring plane along ballistic trajectories is approximated by the Keplerian timescale. At $r=2R_{\rm s}$, this timescale is $(GM_\mathrm{s}/(2R_\mathrm{s})^3)^{-1/2}\sim10^4\, \mathrm{s}$, where $R_{\rm s}$ and $M_{\rm s}$ are Saturn's radius and mass, respectively.
The collision timescale between molecules in the ring atmosphere is $\sim 10^7\, \mathrm{s}$, estimated using the number density of oxygen molecules near the ring plane at $r=2R_{\rm s}$ ($\sim 10^4\, \mathrm{cm^{-3}}$;\citealp{Tseng2010-xc}), a collision cross section of $10^{-15}\, \mathrm{cm^2}$, and a thermal velocity of $\sim 10^4\, \mathrm{cm/s}$ at 100 K.
The timescales of photoionization and photodissociation of C, \ce{C2}, and \ce{C2H2} at Saturn's orbital distance are $\sim 10^8$--$10^9$ s \citep{Huebner1992-mj}.
These timescale estimates suggest that impact-generated species generally collide with ring particles before significant gas-phase collisions or photochemical reactions occur.
}. 
However, their subsequent fate depends on their volatility and reactivity. Approximately half or more of the carbon initially contained in micrometeoroids is converted into CO in vapor plumes (Sect.~\ref{sec:CO_production}). Because of its high volatility, CO is unlikely to be retained on ring particles and is expected to eventually be lost from the rings through radial diffusion and photochemical reactions (Appendix B). In contrast, other carbon-bearing species may be retained on ring-particle surfaces upon reimpact and thus contribute to the carbonaceous composition of the rings.

Whether these species are retained on ring particles depends on their adsorption efficiency upon reimpact, which remains uncertain. Molecules returning ballistically to the ring plane at high velocities are not necessarily adsorbed efficiently and may instead be reflected from the surface, because the sticking probability can decrease with increasing kinetic energy of the incident species \citep{Al-Halabi2002-hc,Batista2005-lj}. They may also undergo dissociation or ionization because their kinetic energies upon reimpact ($\gtrsim1000\,\mathrm{kJ/mol}$) can be comparable to or greater than molecular bond energies ($\sim100$--$1000\,\mathrm{kJ/mol}$) and ionization energies ($\gtrsim1000\,\mathrm{kJ/mol}$). In addition, the high kinetic energies of incident species may promote chemical reactions with species on the surfaces \citep{Grayson2022-xi}. Determining the outcomes of energetic collisions between impact-generated species and the ring particles is therefore an important subject for future work.

Before being lost from the rings through radial diffusion, these impact-generated species may encounter ring particles thousands of times (Appendix B). Repeated collisions can gradually dissipate their kinetic energy into the icy surfaces of ring particles and increase the probability of eventual adsorption.
While species with low desorption energies, such as CO, are expected to desorb rapidly from water-ice surfaces even if they are temporarily adsorbed, species with relatively high desorption energies and/or high reactivities, such as C, \ce{C2}, and \ce{C2H2}, may be more efficiently retained on ring-particle surfaces. 
Micrometeoroid impacts may therefore lead to the gradual accumulation of impact-generated carbon-bearing species on ring particles. 

Once retained, these species may react with molecules on the icy surface or participate in reactions driven by solar UV irradiation.
Previous studies have shown that atomic carbon, one of the products in our simulations, can participate in reactions on water ice that lead to the formation of molecules such as formaldehyde and ethane \citep{Tsuge2023-pe,Molpeceres2021-vu}. UV irradiation of mixed \ce{H2O}--\ce{CO2}--\ce{NH3} ices has also been shown to produce carbon-bearing molecules such as methanol and formaldehyde \citep{Brundl2026-gr}. These processes illustrate possible pathways through which relatively simple impact-generated carbon species could evolve into more complex organic molecules on ring-particle surfaces.
Spectroscopic observations of Saturn's main rings have revealed an absorption feature near $3.4\,\mu\mathrm{m}$ that has been attributed to aliphatic \ce{CH2} stretching modes \citep{Filacchione2014-tl}. Although the specific carbon-bearing materials or molecules responsible for this feature have not yet been identified, molecules produced through surface reactions involving impact-generated carbon species could potentially contribute to such spectral signatures. Observations have also suggested the presence of carbonaceous materials such as tholins and amorphous carbon in Saturn's ring particles \citep{Poulet2003-wv,Filacchione2014-tl,Cuzzi2018-as,Ciarniello2019-db}. UV irradiation and energetic deposition of carbon-bearing species may promote further surface reactions, including carbon--carbon bond formation, potentially leading to the production of more complex organic or carbonaceous material \citep{Cuylle2014-st}.

Thus, although most of the carbon delivered by micrometeoroids is expected to be converted into CO and eventually lost from the rings, the other carbon-bearing products may contribute to the carbonaceous composition of Saturn's rings through reaccretion and subsequent chemical processing on ring-particle surfaces. However, desorption of these species reduces their surface abundances and may eventually lead to their loss from the rings through radial diffusion. The competition between such loss processes and chemical evolution toward more complex organic material in Saturn' rings has not yet been investigated. A quantitative treatment of the long-term fate of reaccreted carbon-bearing species on ring particles, including surface reactions, desorption, and irradiation-induced processing, is therefore an important subject for future work.

\subsection{Implications for the composition of the equatorial inflow}\label{sec:eq_inflow}

\begin{table}[ht]
\centering
\caption{Mass fractions (wt\%) of selected products obtained from our simulations for different vapor $T$--$P$ evolution pathways ((a)--(d); Fig.~\ref{fig:TPrelation}) and different mixing ratios of impactor-derived and target-derived vapors (MR1--3; Table~\ref{table:mixing_ratio}), compared with those inferred for the equatorial inflow from Saturn's rings.}
\label{table:massfrac}
\begin{threeparttable}
\begin{tabular}{lrrrrrrr}\hline
    & \ce{CH4} & \ce{CO2} & \ce{CO} & \ce{N2} & \ce{H2O} & \ce{NH3} & Organics\tnote{a} \\ \hline
   (a)-MR1  & <0.001\%\tnote{b} & 0.0033\% & 52\% & <0.0010\%\tnote{b} & 0.0072\% & <0.001\%\tnote{b} & 22\% \\
   (a)-MR2  &  & 0.0012\% & 38\% & & 0.034\% &  & 0.017\% \\
   (a)-MR3  &  & <0.001\% & 22\% & & 0.046\% &  & 0.0030\% \\
   (b)-MR1  &  & <0.001\% & 60\% &  & 0.0074\% &  & 24\% \\
   (b)-MR2  &  & 0.0056\% & 46\% &  & 42\% &  & 0.0038\% \\
   (b)-MR3  &  & 0.0012\% & 24\% &  & 57\% &  & <0.001\% \\ 
   (c)-MR1  &  & <0.001\% & 62\% &  & <0.001\% &  & 23\% \\
   (c)-MR2  &  & 0.0013\% & 47\% &  & 36\% &  & <0.001\% \\
   (c)-MR3  &  & <0.001\% & 25\% &  & 51\% &  & <0.001\% \\ 
   (d)-MR1  &  & <0.001\% & 61\% &  & 0.0017\% &  & 24\% \\
   (d)-MR2  &  & 0.0056\% & 46\% &  & 42\% &  & 0.0038\% \\
   (d)-MR3  &  & 0.0033\% & 24\% &  & 65\% &  & 0.0012\% \\ 
   Equatorial inflow\tnote{c} & 9.0\% & 2.7\% & 15.7\% & 16.4\% & 17.9\% & 3.6\% & 37\% \\ 
   \hline
\end{tabular}
\begin{tablenotes}
\footnotesize
\item[a] For the results of this study, defined as species containing two or more carbon atoms.
\item[b] Blank entries indicate values below 0.001\%.
\item[c] Estimated composition of the equatorial inflow from \citet{Miller2020-mw}.
\end{tablenotes}
\end{threeparttable}
\end{table}

In the Grand Finale of Cassini-Huygens mission, the probe passed between Saturn and the D ring (the innermost ring), enabling in situ analysis of material falling from the rings into Saturn’s atmosphere.
During this phase, it observed the ``equatorial inflow,'' a material flow from the rings to Saturn's atmosphere near the equatorial plane.
Observations of the equatorial inflow by the Ion and Neutral Mass Spectrometer (INMS) revealed that this contains approximately 16-20 wt\% \ce{CO}, 37 wt\% organic materials, whose precise molecular structures are unknown, and only $\sim 1$ wt\% \ce{CO2} \citep{Waite2018-ye, Miller2020-mw}.
This composition is puzzling given that Saturn's main rings are composed predominantly of water ice \citep[e.g.,][]{Zhang2017-cp, Zhang2017-ss}, and carbon in the plume gas of Enceladus---also within the Saturnian system---exists primarily as \ce{CO2} and \ce{CH4} \citep{Postberg2018-rs}.
Our simulations produce a similarly CO-rich and \ce{CO2}-poor composition (Table~\ref{table:massfrac}). Most carbon atoms in the impact vapor plumes are converted into CO as a consequence of the high quench temperatures ($\gtrsim 3000 \,\mathrm{K}$), while substantial amounts of organic-like species are also produced under some conditions. Although the detailed abundance ratios differ from those inferred for the equatorial inflow, these results suggest that hypervelocity impact chemistry may contribute to its CO-rich and organic-rich composition.

However, \ce{CH4}, \ce{N2}, and \ce{NH3}, which constitute substantial fractions of the equatorial inflow, are produced only in negligible amounts in our simulations (Table~\ref{table:massfrac}).
Additional chemical processing may nevertheless modify the composition of the material during or after transport. Since the equatorial inflow reaches Saturn's relatively warm upper atmosphere  \citep [$\sim 340-370$ K;][]{Yelle2018-xh}, thermally driven reactions may occur there. Chemical processing may also be induced by energetic particles trapped in Saturn's magnetosphere or by solar UV irradiation \citep[e.g.,][]{Cooper2018-qu, Roussos2018-nz}. Such secondary processes could contribute to the formation of species that are not efficiently produced in the initial impact vapor plumes.

A further discrepancy concerns the mass flux. 
The micrometeoroid mass flux onto Saturn's A and B rings is estimated to be $\sim300\,\mathrm{kg/s}$ \citep{Kempf2023-xb}. Even as an upper-limit estimate, assuming that the entire micrometeoroid mass enters Saturn's atmosphere as vapor and that an equal mass of ring material is vaporized and transported with it yields a total influx of only $\sim700\,\mathrm{kg/s}$. This is substantially smaller than the inferred equatorial inflow rate of $4,800-45,000 \, \rm kg/s$ \citep{Waite2018-ye}. Micrometeoroid impacts alone are therefore unlikely to account for the entire equatorial inflow.

Nevertheless, the vapor-plume chemistry investigated in this study may still provide insight into the observed composition of the equatorial inflow through another mechanism. 
Based on photochemical modeling of Saturn's upper atmosphere and comparisons with observations, \citet{Moses2023-sd} suggested that the equatorial inflow may either originate from transient, relatively recent events, such as disturbances within the D ring, or consist predominantly of solid particles that are vaporized upon collision with the INMS instrument, thereby producing the observed gas-phase composition.
In addition, differences in the latitudinal distributions of the detected species have been interpreted as evidence that the equatorial inflow contains a mixture of gas and organic nanograins \citep{Waite2018-ye, Miller2020-mw}.
The relative velocity of such spacecraft-particle collisions was approximately 30 km/s, comparable to the velocities considered here for micrometeoroid impacts onto ring particles. Therefore, part of the composition measured by INMS may have been produced through chemical processes analogous to those investigated in this study: vaporization of the impacting material, followed by high-temperature chemical processing and quenching during rapid cooling and decompression. If so, the CO-rich composition inferred from the INMS measurements may partly reflect impact-induced chemistry occurring during detection, rather than solely the original composition of the inflowing material, because preferential CO formation is a general consequence of small-scale hypervelocity impacts (Sect.~\ref{sec:CO_production}).

A more comprehensive understanding of the chemical evolution of Saturn's rings and the origin of the equatorial inflow will require consideration of multiple processes, including micrometeoroid impacts, thermal chemistry near the planet, energetic-particle-driven reactions, transient dynamical events, and impact-induced chemistry during spacecraft detection. Quantifying the relative contributions of these processes remains an important subject for future work.

\section{Summary}\label{Summary}

We investigated the chemical evolution of C-N-O-H-bearing vapor generated by hypervelocity micrometeoroid impacts onto Saturn's rings using a Monte Carlo-based chemical reaction model. We considered an impact velocity of $30 \,\mathrm{km/s}$ \, four $T$--$P$ evolution pathways, and three mixing ratios between impactor-derived vapor and target-derived \ce{H2O} vapor.

The main findings are summarized as follows:
\begin{enumerate}

\item Rapid cooling and decompression of the small impact-generated vapor plumes cause chemical reactions to quench at relatively high temperatures ($\sim2800$--$4800$ K). The final composition therefore retains characteristics of high-temperature chemistry.

\item The major final species are H radicals, CO, \ce{H2}, and \ce{H2O}, depending on the $T$--$P$ pathway and water-vapor mixing ratio. Reactive radicals also remain abundant because of the high quench temperatures.

\item CO is the dominant carbon-bearing species over most of the conditions explored. This preferential CO formation is a robust consequence of high-temperature quenching associated with the small impactor size and high impact velocity. \ce{C2}, \ce{C2H2}, and larger carbon-bearing species are also produced, particularly under water-poor conditions.

\item Since CO is highly volatile and inefficiently retained on icy ring particles, impact-generated CO is expected to contribute to Saturn's ring atmosphere. Once ionized, \ce{CO+} may be lost from the rings either by precipitation into Saturn's atmosphere along magnetic field lines as ring rain or by outward transport.

\item Other carbon-bearing products may reaccrete onto ring particles before becoming ionized. After adsorption, these species may undergo further surface processing, potentially driven by reactions with other reactive species or by UV irradiation, and evolve into more complex organic material inferred from observations of the rings.

\end{enumerate}

Our results also suggest two possible connections to recent ALMA and Cassini observations.
Recent ALMA observations indicate a marginal enhancement in the number density of CO near $60^{\circ}\mathrm{N}$ in Saturn's stratosphere \citep{Bardet2026-gd}. 
Because \ce{CO+} derived from impact-generated CO may be delivered to Saturn's high-latitude atmosphere, the efficient production of CO by micrometeoroid impacts on the rings could contribute to this CO enhancement, as discussed in Sect.~\ref{sec:transport}.

The CO-rich and \ce{CO2}-poor vapor produced in our simulations is qualitatively similar to the composition inferred for the equatorial inflow observed during the Cassini Grand Finale. However, micrometeoroid impacts alone are unlikely to account for the total equatorial inflow because they cannot reproduce all of its major species and provide a substantially smaller mass flux, as discussed in Sect.~\ref{sec:eq_inflow}. Nevertheless, hypervelocity impact chemistry may contribute to its CO- and organic-rich composition.

Future work should investigate the fate of impact products after their release from vapor plumes, including energetic collisions with ring particles, adsorption onto ring-particle surfaces, photoionization, magnetospheric transport, and delivery to Saturn's atmosphere. Incorporating these processes will be essential for evaluating the long-term contribution of micrometeoroid impacts to the carbonaceous composition of the rings, the formation of the ring atmosphere, and the chemical interaction between Saturn's rings and atmosphere.
 
\section*{Acknowledgments}
We would like to thank Yasuhito Sekine, Hidenori Genda, Frank Postberg, and Sebastien Charnoz for their insightful discussions and valuable feedback.
This work was supported by JSPS KAKENHI Grant Numbers JP21H04512, and JP25KJ1254.

\printcredits

\bibliographystyle{cas-model2-names}

\bibliography{reference}

@ARTICLE{Linti2025-zr,
  title     = "A dust halo from Saturn’s main rings extending several Saturnian
               radii above the ring plane",
  author    = "Linti, Simon and Postberg, Frank and Hsu, Hsiang-Wen and Schmidt,
               Jürgen and Hillier, Jon K and Nölle, Lenz and Fischer, Christian
               and Srama, Ralf",
  journal   = "Planet. Sci. J.",
  publisher = "American Astronomical Society",
  volume    =  6,
  number    =  11,
  pages     =  273,
  month     =  nov,
  year      =  2025
}

@ARTICLE{Sugita2003-qb,
  title     = "Interactions between impact‐induced vapor clouds and the ambient
               atmosphere: 1. Spectroscopic observations using diatomic
               molecular emission",
  author    = "Sugita, Seiji and Schultz, Peter H",
  journal   = "J. Geophys. Res.",
  publisher = "American Geophysical Union (AGU)",
  volume    =  108,
  number    = "E6",
  month     =  jun,
  year      =  2003,
  language  = "en"
}

@ARTICLE{Sugita2003-hu,
  title     = "Interactions between impact‐induced vapor clouds and the ambient
               atmosphere: 2. Theoretical modeling",
  author    = "Sugita, Seiji and Schultz, Peter H",
  journal   = "J. Geophys. Res.",
  publisher = "American Geophysical Union (AGU)",
  volume    =  108,
  number    = "E6",
  month     =  jun,
  year      =  2003,
  language  = "en"
}

@ARTICLE{Sanderson,
  title     = "Chemical Bonds and Bond Energy",
  author    = "Sanderson, R. T.",
  publisher = "Academic Press",
  year      =  1976,
  language  = "en"
}

@ARTICLE{Furukawa2015-xx,
  title    = "Nucleobase and amino acid formation through impacts of meteorites
              on the early ocean",
  author   = "Furukawa, Yoshihiro and Nakazawa, Hiromoto and Sekine, Toshimori
              and Kobayashi, Takamichi and Kakegawa, Takeshi",
  journal  = "Earth Planet. Sci. Lett.",
  volume   =  429,
  pages    = "216--222",
  month    =  nov,
  year     =  2015
}

@ARTICLE{Takeuchi2020-yr,
  title    = "Impact-induced amino acid formation on Hadean Earth and Noachian
              Mars",
  author   = "Takeuchi, Yuto and Furukawa, Yoshihiro and Kobayashi, Takamichi
              and Sekine, Toshimori and Terada, Naoki and Kakegawa, Takeshi",
  journal  = "Sci. Rep.",
  volume   =  10,
  number   =  1,
  pages    =  9220,
  month    =  jun,
  year     =  2020,
  language = "en"
}

@ARTICLE{Ochiai2025,
  title     = "Exploring impact vapor plume reactions from asteroidal impacts:
               Monte Carlo simulations and implications for biomolecules
               synthesis",
  author    = "Ochiai, Yoko and Ida, Shigeru and Shoji, Daigo",
  journal   = "Icarus",
  publisher = "Elsevier BV",
  volume    =  442,
  number    =  116736,
  pages     = "116736",
  month     =  dec,
  year      =  2025,
  copyright = "http://creativecommons.org/licenses/by/4.0/",
  language  = "en"
}

@ARTICLE{Ochiai2024,
  title     = "Monte Carlo simulation of {UV}-driven synthesis of complex
               organic molecules on icy grain surfaces",
  author    = "Ochiai, Y and Ida, S and Shoji, D",
  journal   = "Astron. Astrophys.",
  publisher = "EDP Sciences",
  volume    =  687,
  pages     = "A232",
  month     =  jul,
  year      =  2024
}

@ARTICLE{Waite2018-ye,
  title     = "Chemical interactions between Saturn's atmosphere and its rings",
  author    = "Waite, Jr, J H and Perryman, R S and Perry, M E and Miller, K E
               and Bell, J and Cravens, T E and Glein, C R and Grimes, J and
               Hedman, M and Cuzzi, J and Brockwell, T and Teolis, B and Moore,
               L and Mitchell, D G and Persoon, A and Kurth, W S and Wahlund,
               J-E and Morooka, M and Hadid, L Z and Chocron, S and Walker, J
               and Nagy, A and Yelle, R and Ledvina, S and Johnson, R and Tseng,
               W and Tucker, O J and Ip, W-H",
  journal   = "Science",
  publisher = "American Association for the Advancement of Science (AAAS)",
  volume    =  362,
  number    =  6410,
  pages     = "eaat2382",
  month     =  oct,
  year      =  2018,
  language  = "en"
}

@ARTICLE{Miller2020-mw,
  title     = "Cassini {INMS} constraints on the composition and latitudinal
               fractionation of Saturn ring rain material",
  author    = "Miller, K E and Waite, Jr, J H and Perryman, R S and Perry, M E
               and Bouquet, A and Magee, B A and Bolton, B and Brockwell, T and
               Hedman, M M and Glein, C R",
  journal   = "Icarus",
  publisher = "Elsevier BV",
  volume    =  339,
  number    =  113595,
  pages     =  113595,
  month     =  mar,
  year      =  2020,
  language  = "en"
}

@ARTICLE{Hyodo2025-fu,
  title     = "Pollution resistance of Saturn's ring particles during
               micrometeoroid impact",
  author    = "Hyodo, Ryuki and Genda, Hidenori and Madeira, Gustavo",
  journal   = "Nat. Geosci.",
  publisher = "Springer Science and Business Media LLC",
  volume    =  18,
  number    =  1,
  pages     = "44--49",
  year      =  2025,
  copyright = "https://creativecommons.org/licenses/by-nc-nd/4.0",
  language  = "en"
}

@ARTICLE{Linti2024-ii,
  title     = "Iron depletion in mineral dust grains from Saturn’s main rings",
  author    = "Linti, Simon and Postberg, Frank and Hsu, Hsiang-Wen and Hillier,
               Jon K and Fischer, Christian and Trieloff, Mario and Schmidt,
               Jürgen and Kempf, Sascha and Srama, Ralf",
  journal   = "Mon. Not. R. Astron. Soc.",
  publisher = "Oxford University Press (OUP)",
  volume    =  529,
  number    =  2,
  pages     = "1207--1221",
  month     =  mar,
  year      =  2024,
  language  = "en"
}

@ARTICLE{Hsu2018-wi,
  title     = "In situ collection of dust grains falling from Saturn's rings
               into its atmosphere",
  author    = "Hsu, Hsiang-Wen and Schmidt, J{\"u}rgen and Kempf, Sascha and
               Postberg, Frank and Moragas-Klostermeyer, Georg and Sei{\ss},
               Martin and Hoffmann, Holger and Burton, Marcia and Ye, Shengyi
               and Kurth, William S and Hor{\'a}nyi, Mih{\'a}ly and Khawaja,
               Nozair and Spahn, Frank and Schirdewahn, Daniel and O'Donoghue,
               James and Moore, Luke and Cuzzi, Jeff and Jones, Geraint H and
               Srama, Ralf",
  journal   = "Science",
  publisher = "American Association for the Advancement of Science (AAAS)",
  volume    =  362,
  number    =  6410,
  pages     = "eaat3185",
  month     =  oct,
  year      =  2018,
  copyright = "http://www.sciencemag.org/about/science-licenses-journal-article-reuse",
  language  = "en"
}

@ARTICLE{Kempf2023-xb,
  title    = "Micrometeoroid infall onto Saturn's rings constrains their age to
              no more than a few hundred million years",
  author   = "Kempf, Sascha and Altobelli, Nicolas and Schmidt, J{\"u}rgen and
              Cuzzi, Jeffrey N and Estrada, Paul R and Srama, Ralf",
  journal  = "Sci. Adv.",
  volume   =  9,
  number   =  19,
  pages    = "eadf8537",
  month    =  may,
  year     =  2023,
  language = "en"
}

@ARTICLE{Takehara2022-si,
  title     = "Monte Carlo simulation of sugar synthesis on icy dust particles
               intermittently irradiated by {UV} in a protoplanetary disk",
  author    = "Takehara, Hitoshi and Shoji, Daigo and Ida, Shigeru",
  journal   = "Astron. Astrophys. Suppl. Ser.",
  publisher = "EDP Sciences",
  volume    =  662,
  pages     = "A76",
  month     =  jun,
  year      =  2022,
  language  = "en"
}

@ARTICLE{Chan2020-is,
  title     = "Organics preserved in anhydrous interplanetary dust particles:
               Pristine or not?",
  author    = "Chan, Queenie H S and Franchi, Ian A and Zhao, Xuchao and
               Stephant, Alice and Wright, Ian P and Alexander, Conel M O'd",
  journal   = "Meteorit. Planet. Sci.",
  publisher = "Wiley",
  volume    =  55,
  number    =  6,
  pages     = "1320--1348",
  month     =  jun,
  year      =  2020,
  language  = "en"
}

@ARTICLE{Zeldovich1967-ki,
  title     = "Physics of shock waves and high-temperature hydrodynamic
               phenomena, vol. 1",
  author    = "Zel'dovich, Ya B and Raizer, Yu P and Hayes, Wallace D and
               Probstein, Ronald F and Gill, Stephen P",
  journal   = "J. Appl. Mech.",
  publisher = "ASME International",
  volume    =  34,
  number    =  4,
  pages     = "1055--1055",
  month     =  dec,
  year      =  1967,
  language  = "en"
}

@ARTICLE{Flynn2008-hy,
  title     = "Organic matter in interplanetary dust particles",
  author    = "Flynn, G J and Keller, L P and Wirick, S and Jacobsen, C",
  journal   = "Proc. Int. Astron. Union",
  publisher = "Cambridge University Press (CUP)",
  volume    =  4,
  number    = "S251",
  pages     = "267--276",
  month     =  feb,
  year      =  2008,
  language  = "en"
}

@ARTICLE{Durisen2023-kk,
  title     = "Large mass inflow rates in Saturn’s rings due to ballistic
               transport and mass loading",
  author    = "Durisen, Richard H and Estrada, Paul R",
  journal   = "Icarus",
  publisher = "Elsevier BV",
  volume    =  400,
  number    =  115221,
  pages     =  115221,
  month     =  aug,
  year      =  2023,
  language  = "en"
}

@INCOLLECTION{Postberg2018-rs,
  title     = "Plume and Surface Composition of Enceladus",
  booktitle = "Enceladus and the Icy Moons of Saturn",
  author    = "Postberg, F and Clark, R N and Hansen, C J and Coates, A J and
               Dalle Ore, C M and Scipioni, F and Hedman, M M and Waite, J H",
  publisher = "The University of Arizona Press",
  year      =  2018
}

@ARTICLE{Yelle2018-xh,
  title     = "Thermal structure and composition of Saturn's upper atmosphere
               from cassini/ion neutral mass spectrometer measurements",
  author    = "Yelle, Roger V and Serigano, J and Koskinen, T T and Hörst, S M
               and Perry, M E and Perryman, R S and Waite, Jr, J Hunter",
  journal   = "Geophys. Res. Lett.",
  publisher = "American Geophysical Union (AGU)",
  volume    =  45,
  number    =  20,
  pages     = "10,951--10,958",
  month     =  oct,
  year      =  2018,
  language  = "en"
}

@ARTICLE{Cooper2018-qu,
  title     = "Energetic radiation from galactic cosmic ray interactions with
               Saturn's main rings",
  author    = "Cooper, John F and Sturner, Steven J",
  journal   = "J. Geophys. Res. Space Phys.",
  publisher = "American Geophysical Union (AGU)",
  volume    =  123,
  number    =  9,
  pages     = "7473--7485",
  month     =  sep,
  year      =  2018,
  language  = "en"
}

@ARTICLE{Roussos2018-nz,
  title     = "A radiation belt of energetic protons located between Saturn and
               its rings",
  author    = "Roussos, E and Kollmann, P and Krupp, N and Kotova, A and
               Regoli, L and Paranicas, C and Mitchell, D G and Krimigis, S M
               and Hamilton, D and Brandt, P and Carbary, J and Christon, S and
               Dialynas, K and Dandouras, I and Hill, M E and Ip, W H and
               Jones, G H and Livi, S and Mauk, B H and Palmaerts, B and
               Roelof, E C and Rymer, A and Sergis, N and Smith, H T",
  journal   = "Science",
  publisher = "American Association for the Advancement of Science (AAAS)",
  volume    =  362,
  number    =  6410,
  pages     = "eaat1962",
  month     =  oct,
  year      =  2018,
  copyright = "http://www.sciencemag.org/about/science-licenses-journal-article-reuse",
  language  = "en"
}

@ARTICLE{Ishimaru2010-di,
  title    = "A hydrocode calculation coupled with reaction kinetics of carbon
              compounds within an impact vapor plume and its implications for
              cometary impacts on Galilean satellites",
  author   = "Ishimaru, Ryo and Senshu, Hiroki and Sugita, Seiji and Matsui,
              Takafumi",
  journal  = "Icarus",
  volume   =  210,
  number   =  1,
  pages    = "411--423",
  month    =  nov,
  year     =  2010
}

@ARTICLE{Schaefer2010-an,
  title     = "Chemistry of atmospheres formed during accretion of the Earth and
               other terrestrial planets",
  author    = "Schaefer, Laura and Fegley, Jr, Bruce",
  journal   = "Icarus",
  publisher = "Elsevier BV",
  volume    =  208,
  number    =  1,
  pages     = "438--448",
  month     =  jul,
  year      =  2010,
  language  = "en"
}

@ARTICLE{FASTCHEM,
  title     = "{FastChem} 2 : an improved computer program to determine the
               gas-phase chemical equilibrium composition for arbitrary element
               distributions",
  author    = "Stock, Joachim W and Kitzmann, Daniel and Patzer, A Beate C",
  journal   = "Mon. Not. R. Astron. Soc.",
  publisher = "Oxford University Press (OUP)",
  volume    =  517,
  number    =  3,
  pages     = "4070--4080",
  month     =  nov,
  year      =  2022,
  copyright = "https://academic.oup.com/journals/pages/open\_access/funder\_policies/chorus/standard\_publication\_model",
  language  = "en"
}

@BOOK{Atkins,
  title     = "Atkins' physical chemistry",
  author    = "Atkins, Peter and De Paula, Julio and Keeler, James",
  publisher = "Oxford University Press",
  edition   =  11,
  month     =  dec,
  year      =  2017,
  address   = "London, England",
  language  = "en"
}

@ARTICLE{Martins2013-pz,
  title     = "Shock synthesis of amino acids from impacting cometary and icy
               planet surface analogues",
  author    = "Martins, Zita and Price, Mark C and Goldman, Nir and Sephton,
               Mark A and Burchell, Mark J",
  journal   = "Nat. Geosci.",
  publisher = "Springer Science and Business Media LLC",
  volume    =  6,
  number    =  12,
  pages     = "1045--1049",
  month     =  dec,
  year      =  2013,
  language  = "en"
}

@ARTICLE{Zhang2017-cp,
  title     = "Exposure age of Saturn's A and {B} rings, and the Cassini
               Division as suggested by their non-icy material content",
  author    = "Zhang, Z and Hayes, A G and Janssen, M A and Nicholson, P D and
               Cuzzi, J N and de Pater, I and Dunn, D E",
  journal   = "Icarus",
  publisher = "Elsevier BV",
  volume    =  294,
  pages     = "14--42",
  month     =  sep,
  year      =  2017,
  language  = "en"
}

@ARTICLE{Zhang2017-ss,
  title     = "Cassini microwave observations provide clues to the origin of
               Saturn's {C} ring",
  author    = "Zhang, Z and Hayes, A G and Janssen, M A and Nicholson, P D and
               Cuzzi, J N and de Pater, I and Dunn, D E and Estrada, P R and
               Hedman, M M",
  journal   = "Icarus",
  publisher = "Elsevier BV",
  volume    =  281,
  pages     = "297--321",
  month     =  jan,
  year      =  2017,
  language  = "en"
}

@ARTICLE{Moses2023-sd,
  title     = "Saturn’s atmospheric response to the large influx of ring
               material inferred from Cassini {INMS} measurements",
  author    = "Moses, Julianne I and Brown, Zarah L and Koskinen, Tommi T and
               Fletcher, Leigh N and Serigano, Joseph and Guerlet, Sandrine and
               Moore, Luke and Waite, Jr, J Hunter and Ben-Jaffel, Lotfi and
               Galand, Marina and Chadney, Joshua M and Hörst, Sarah M and
               Sinclair, James A and Vuitton, Veronique and Müller-Wodarg, Ingo",
  journal   = "Icarus",
  publisher = "Elsevier BV",
  volume    =  391,
  number    =  115328,
  pages     =  115328,
  month     =  feb,
  year      =  2023,
  language  = "en"
}

@ARTICLE{Bardet2026-gd,
  title         = "Surveying exogenous species in Saturn with {ALMA} {I}.
                   Detecting and Mapping {CO}",
  author        = "Bardet, Deborah and Fouchet, Thierry and Cavalié, Thibault
                   and Moreno, Raphaël and Lellouch, Emmanuel and Lefour,
                   Camille and Benmahi, Bilal and Guerlet, Sandrine",
  journal       = "arXiv [astro-ph.EP]",
  month         =  jan,
  year          =  2026,
  archivePrefix = "arXiv",
  primaryClass  = "astro-ph.EP"
}

@ARTICLE{Tseng2010-xc,
  title     = "The structure and time variability of the ring atmosphere and
               ionosphere",
  author    = "Tseng, W-L and Ip, W-H and Johnson, R E and Cassidy, T A and
               Elrod, M K",
  journal   = "Icarus",
  publisher = "Elsevier BV",
  volume    =  206,
  number    =  2,
  pages     = "382--389",
  month     =  apr,
  year      =  2010,
  language  = "en"
}

@ARTICLE{Johnson2006-aj,
  title     = "Production, ionization and redistribution of {O2} in Saturn's
               ring atmosphere",
  author    = "Johnson, R E and Luhmann, J G and Tokar, R L and Bouhram, M and
               Berthelier, J J and Sittler, E C and Cooper, J F and Hill, T W
               and Smith, H T and Michael, M and Liu, M and Crary, F J and
               Young, D T",
  journal   = "Icarus",
  publisher = "Elsevier BV",
  volume    =  180,
  number    =  2,
  pages     = "393--402",
  month     =  feb,
  year      =  2006,
  language  = "en"
}

@ARTICLE{Waite2005-mn,
  title     = "Oxygen ions observed near Saturn's A ring",
  author    = "Waite, Jr, J H and Cravens, T E and Ip, W-H and Kasprzak, W T and
               Luhmann, J G and McNutt, R L and Niemann, H B and Yelle, R V and
               Mueller-Wodarg, I and Ledvina, S A and Scherer, S",
  journal   = "Science",
  publisher = "American Association for the Advancement of Science (AAAS)",
  volume    =  307,
  number    =  5713,
  pages     = "1260--1262",
  month     =  feb,
  year      =  2005,
  language  = "en"
}

@ARTICLE{Moses2000-fe,
  title     = "Photochemistry of Saturn's atmosphere {II}. Effects of an influx
               of external oxygen",
  author    = "Moses, J",
  journal   = "Icarus",
  publisher = "Elsevier BV",
  volume    =  145,
  number    =  1,
  pages     = "166--202",
  month     =  may,
  year      =  2000,
  language  = "en"
}

@ARTICLE{Farmer2007-me,
  title     = "How much oxygen is too much? Constraining Saturn's ring
               atmosphere",
  author    = "Farmer, A and Goldreich, P",
  journal   = "Icarus",
  publisher = "Elsevier BV",
  volume    =  188,
  number    =  1,
  pages     = "108--119",
  month     =  may,
  year      =  2007,
  language  = "en"
}

@ARTICLE{Huebner1992-mj,
  title     = "Solar photo rates for planetary atmospheres and atmospheric
               pollutants",
  author    = "Huebner, W F and Keady, J J and Lyon, S P",
  journal   = "Astrophys. Space Sci.",
  publisher = "Springer Science and Business Media LLC",
  volume    =  195,
  number    =  1,
  pages     = "1--294",
  year      =  1992,
  language  = "en"
}

@ARTICLE{Smith2008-uj,
  title     = "Enceladus: A potential source of ammonia products and molecular
               nitrogen for Saturn's magnetosphere: {SATURN}'{S}
               {MAGNETOSPHERIC} {NITROGEN} {SOURCES}",
  author    = "Smith, H T and Shappirio, M and Johnson, R E and Reisenfeld, D
               and Sittler, E C and Crary, F J and McComas, D J and Young, D T",
  journal   = "J. Geophys. Res.",
  publisher = "American Geophysical Union (AGU)",
  volume    =  113,
  number    = "A11",
  month     =  nov,
  year      =  2008,
  language  = "en"
}

@ARTICLE{Martens2008-we,
  title     = "Observations of molecular oxygen ions in Saturn's inner
               magnetosphere",
  author    = "Martens, Hilary R and Reisenfeld, Daniel B and Williams, John D
               and Johnson, Robert E and Smith, H Todd",
  journal   = "Geophys. Res. Lett.",
  publisher = "American Geophysical Union (AGU)",
  volume    =  35,
  number    =  20,
  month     =  oct,
  year      =  2008,
  language  = "en"
}

@ARTICLE{Kempf2005-yl,
  title     = "Composition of saturnian stream particles",
  author    = "Kempf, Sascha and Srama, Ralf and Postberg, Frank and Burton,
               Marcia and Green, Simon F and Helfert, Stefan and Hillier, Jon K
               and McBride, Neil and McDonnell, J Anthony M and
               Moragas-Klostermeyer, Georg and Roy, Mou and Grün, Eberhard",
  journal   = "Science",
  publisher = "American Association for the Advancement of Science (AAAS)",
  volume    =  307,
  number    =  5713,
  pages     = "1274--1276",
  month     =  feb,
  year      =  2005,
  language  = "en"
}

@INPROCEEDINGS{Keller1994-gr,
  title      = "Carbon in primitive interplanetary dust particles",
  booktitle  = "{AIP} Conference Proceedings",
  author     = "Keller, Lindsay P and Thomas, Kathie L and McKay, David S",
  publisher  = "AIP",
  year       =  1994,
  conference = "Analysis of interplanetary dust: NASA/LPI workshop",
  location   = "Houston, Texas (USA)"
}

@ARTICLE{Salamone2021-aq,
  title     = "Bimodal {Evans–Polanyi} Relationships in Hydrogen Atom Transfer
               from {C}({sp3})–H Bonds to the Cumyloxyl Radical. A Combined
               Time-Resolved Kinetic and Computational Study",
  author    = "Salamone, Michela and Galeotti, Marco and Romero-Montalvo,
               Eduardo and van Santen, Jeffrey A and Groff, Benjamin D and
               Mayer, James M and DiLabio, Gino A and Bietti, Massimo",
  journal   = "J. Am. Chem. Soc.",
  publisher = "American Chemical Society",
  volume    =  143,
  number    =  30,
  pages     = "11759--11776",
  month     =  aug,
  year      =  2021
}

@ARTICLE{Yang2024-dg,
  title     = "The Bell-Evans-Polanyi relation for hydrogen evolution reaction
               from first-principles",
  author    = "Yang, Timothy T and Saidi, Wissam A",
  journal   = "npj Computational Materials",
  publisher = "Nature Publishing Group",
  volume    =  10,
  number    =  1,
  pages     = "1--6",
  month     =  may,
  year      =  2024,
  language  = "en"
}

@ARTICLE{Young2005-uc,
  title     = "Composition and dynamics of plasma in Saturn's magnetosphere",
  author    = "Young, D T and Berthelier, J-J and Blanc, M and Burch, J L and
               Bolton, S and Coates, A J and Crary, F J and Goldstein, R and
               Grande, M and Hill, T W and Johnson, R E and Baragiola, R A and
               Kelha, V and McComas, D J and Mursula, K and Sittler, E C and
               Svenes, K R and Szegö, K and Tanskanen, P and Thomsen, M F and
               Bakshi, S and Barraclough, B L and Bebesi, Z and Delapp, D and
               Dunlop, M W and Gosling, J T and Furman, J D and Gilbert, L K and
               Glenn, D and Holmlund, C and Illiano, J-M and Lewis, G R and
               Linder, D R and Maurice, S and McAndrews, H J and Narheim, B T
               and Pallier, E and Reisenfeld, D and Rymer, A M and Smith, H T
               and Tokar, R L and Vilppola, J and Zinsmeyer, C",
  journal   = "Science",
  publisher = "American Association for the Advancement of Science (AAAS)",
  volume    =  307,
  number    =  5713,
  pages     = "1262--1266",
  month     =  feb,
  year      =  2005,
  language  = "en"
}

@ARTICLE{Tokar2005-mv,
  title     = "Cassini observations of the thermal plasma in the vicinity of
               Saturn's main rings and the {F} and {G} rings: {PLASMA} {IN}
               {THE} {VICINITY} {OF} {SATURN}'{S} {RINGS}",
  author    = "Tokar, R L and Johnson, R E and Thomsen, M F and Delapp, D M and
               Baragiola, R A and Francis, M F and Reisenfeld, D B and Fish, B A
               and Young, D T and Crary, F J and Coates, A J and Gurnett, D A
               and Kurth, W S",
  journal   = "Geophys. Res. Lett.",
  publisher = "American Geophysical Union (AGU)",
  volume    =  32,
  number    =  14,
  month     =  jul,
  year      =  2005,
  language  = "en"
}

@ARTICLE{Filacchione2014-tl,
  title     = "{Cassini–VIMS} observations of Saturn’s main rings: {I}. Spectral
               properties and temperature radial profiles variability with phase
               angle and elevation",
  author    = "Filacchione, G and Ciarniello, M and Capaccioni, F and Clark, R N
               and Nicholson, P D and Hedman, M M and Cuzzi, J N and Cruikshank,
               D P and Dalle Ore, C M and Brown, R H and Cerroni, P and
               Altobelli, N and Spilker, L J",
  journal   = "Icarus",
  publisher = "Elsevier BV",
  volume    =  241,
  number    = "C",
  pages     = "45--65",
  month     =  oct,
  year      =  2014
}

@ARTICLE{Ciarniello2019-db,
  title     = "Cassini-{VIMS} observations of Saturn’s main rings: {II}. A
               spectrophotometric study by means of Monte Carlo ray-tracing and
               Hapke’s theory",
  author    = "Ciarniello, M and Filacchione, G and D'Aversa, E and Capaccioni,
               F and Nicholson, P D and Cuzzi, J N and Clark, R N and Hedman, M
               M and Dalle Ore, C M and Cerroni, P and Plainaki, C and Spilker,
               L J",
  journal   = "Icarus",
  publisher = "Elsevier BV",
  volume    =  317,
  pages     = "242--265",
  month     =  jan,
  year      =  2019,
  language  = "en"
}

@ARTICLE{Cuzzi2018-as,
  title     = "{HST}-{STIS} spectra and the redness of Saturn’s rings",
  author    = "Cuzzi, Jeffrey N and French, Richard G and Hendrix, Amanda R and
               Olson, Daniel M and Roush, Ted and Vahidinia, Sanaz",
  journal   = "Icarus",
  publisher = "Elsevier BV",
  volume    =  309,
  pages     = "363--388",
  month     =  jul,
  year      =  2018,
  language  = "en"
}

@ARTICLE{Tsuge2023-pe,
  title     = "Surface diffusion of carbon atoms as a driver of interstellar
               organic chemistry",
  author    = "Tsuge, Masashi and Molpeceres, Germán and Aikawa, Yuri and
               Watanabe, Naoki",
  journal   = "Nat. Astron.",
  publisher = "Springer Science and Business Media LLC",
  volume    =  7,
  number    =  11,
  pages     = "1351--1358",
  month     =  sep,
  year      =  2023,
  language  = "en"
}

@ARTICLE{Brundl2026-gr,
  title     = "The photochemistry of irradiated Enceladus ice analogues:
               Implications for the formation of ozone and carbon trioxide",
  author    = "Bründl, T-M and Terwisscha van Scheltinga, J and Cazaux, S and
               Chuang, K-J and Linnartz, H",
  journal   = "Icarus",
  publisher = "Elsevier BV",
  volume    =  444,
  number    =  116751,
  pages     =  116751,
  month     =  jan,
  year      =  2026,
  language  = "en"
}

@ARTICLE{Hyodo2026-it,
  title     = "Numerical simulations of hypervelocity micrometeoroid impacts:
               Rocky impactors onto icy targets and the role of porosity",
  author    = "Hyodo, Ryuki and Wakita, Shigeru and Johnson, Brandon C",
  journal   = "Earth Planet. Sci. Lett.",
  publisher = "Elsevier BV",
  volume    =  690,
  number    =  120179,
  pages     = "120179",
  month     =  sep,
  year      =  2026,
  copyright = "http://creativecommons.org/licenses/by/4.0/",
  language  = "en"
}

@ARTICLE{Poulet2003-wv,
  title     = "Compositions of Saturn's rings A, {B}, and {C} from high
               resolution near-infrared spectroscopic observations",
  author    = "Poulet, F and Cruikshank, D P and Cuzzi, J N and Roush, T L and
               French, R G",
  journal   = "Astron. Astrophys.",
  publisher = "EDP Sciences",
  volume    =  412,
  number    =  1,
  pages     = "305--316",
  month     =  dec,
  year      =  2003
}

@ARTICLE{Flynn1994-ad,
  title     = "Interplanetary dust particles collected from the stratosphere:
               physical, chemical, and mineralogical properties and implications
               for their sources",
  author    = "Flynn, George J",
  journal   = "Planet. Space Sci.",
  publisher = "Elsevier BV",
  volume    =  42,
  number    =  12,
  pages     = "1151--1161",
  month     =  dec,
  year      =  1994,
  language  = "en"
}

@ARTICLE{Guttler2019-ic,
  title     = "Synthesis of the morphological description of cometary dust at
               comet {67P/Churyumov-Gerasimenko}",
  author    = "G{\"u}ttler, C and Mannel, T and Rotundi, A and Merouane, S and
               Fulle, M and Bockel{\'e}e-Morvan, D and Lasue, J and
               Levasseur-Regourd, A C and Blum, J and Naletto, G and Sierks, H
               and Hilchenbach, M and Tubiana, C and Capaccioni, F and
               Paquette, J A and Flandes, A and Moreno, F and Agarwal, J and
               Bodewits, D and Bertini, I and Tozzi, G P and Hornung, K and
               Langevin, Y and Kr{\"u}ger, H and Longobardo, A and Della Corte,
               V and T{\'o}th, I and Filacchione, G and Ivanovski, S L and
               Mottola, S and Rinaldi, G",
  journal   = "Astron. Astrophys.",
  publisher = "EDP Sciences",
  volume    =  630,
  pages     = "A24",
  month     =  oct,
  year      =  2019,
  copyright = "http://creativecommons.org/licenses/by/4.0"
}

@ARTICLE{Batista2005-lj,
  title     = "What determines the sticking probability of water molecules on
               ice?",
  author    = "Batista, Enrique R and Ayotte, Patrick and Bilić, Ante and Kay,
               Bruce D and Jónsson, Hannes",
  journal   = "Phys. Rev. Lett.",
  publisher = "American Physical Society (APS)",
  volume    =  95,
  number    =  22,
  pages     =  223201,
  month     =  nov,
  year      =  2005,
  language  = "en"
}

@ARTICLE{Al-Halabi2002-hc,
  title     = "Sticking of hydrogen atoms to crystalline ice surfaces:
               Dependence on incidence energy and surface temperature",
  author    = "Al-Halabi, A and Kleyn, A W and van Dishoeck, E F and Kroes, G J",
  journal   = "J. Phys. Chem. B",
  publisher = "American Chemical Society (ACS)",
  volume    =  106,
  number    =  25,
  pages     = "6515--6522",
  month     =  jun,
  year      =  2002,
  language  = "en"
}

@ARTICLE{Molpeceres2021-vu,
  title     = "Carbon atom reactivity with amorphous solid water:
               {H2O}-catalyzed formation of {H2CO}",
  author    = "Molpeceres, Germán and Kästner, Johannes and Fedoseev, Gleb and
               Qasim, Danna and Schömig, Richard and Linnartz, Harold and
               Lamberts, Thanja",
  journal   = "J. Phys. Chem. Lett.",
  publisher = "American Chemical Society (ACS)",
  volume    =  12,
  number    =  44,
  pages     = "10854--10860",
  month     =  nov,
  year      =  2021,
  language  = "en"
}

@ARTICLE{Grayson2022-xi,
  title     = "Reactive scattering of water group ions on ice surfaces with
               relevance to Saturn's icy moons",
  author    = "Grayson, Robert W and Goddard, III, William A and Giapis,
               Konstantinos P",
  journal   = "Icarus",
  publisher = "Elsevier BV",
  volume    =  379,
  number    =  114967,
  pages     =  114967,
  month     =  jun,
  year      =  2022,
  language  = "en"
}

@ARTICLE{Al-Halabi2003-kc,
  title     = "Sticking of hyperthermal {CO} to the (0001) face of crystalline
               ice",
  author    = "Al-Halabi, A and Kleyn, A W and van Dishoeck, E F and van Hemert,
               M C and Kroes, G J",
  journal   = "J. Phys. Chem. A",
  publisher = "American Chemical Society (ACS)",
  volume    =  107,
  number    =  49,
  pages     = "10615--10624",
  month     =  dec,
  year      =  2003,
  language  = "en"
}

@ARTICLE{Minissale2022-hk,
  title     = "Thermal desorption of interstellar ices: A review on the
               controlling parameters and their implications from snowlines to
               chemical complexity",
  author    = "Minissale, Marco and Aikawa, Yuri and Bergin, Edwin and Bertin,
               Mathieu and Brown, Wendy A and Cazaux, Stephanie and Charnley,
               Steven B and Coutens, Audrey and Cuppen, Herma M and Guzman,
               Victoria and Linnartz, Harold and McCoustra, Martin R S and
               Rimola, Albert and Schrauwen, Johanna G M and Toubin, Celine and
               Ugliengo, Piero and Watanabe, Naoki and Wakelam, Valentine and
               Dulieu, Francois",
  journal   = "ACS Earth Space Chem.",
  publisher = "American Chemical Society (ACS)",
  volume    =  6,
  number    =  3,
  pages     = "597--630",
  month     =  mar,
  year      =  2022,
  language  = "en"
}

@ARTICLE{Cuylle2014-st,
  title     = "Vacuum ultraviolet photochemistry of solid acetylene: a
               multispectral approach",
  author    = "Cuylle, Steven H and Zhao, Dongfeng and Strazzulla, Giovanni and
               Linnartz, Harold",
  journal   = "Astron. Astrophys.",
  publisher = "EDP Sciences",
  volume    =  570,
  pages     = "A83",
  month     =  oct,
  year      =  2014,
  language  = "en"
}

@ARTICLE{Schaefer2007-eg,
  title     = "Outgassing of ordinary chondritic material and some of its
               implications for the chemistry of asteroids, planets, and
               satellites",
  author    = "Schaefer, Laura and Fegley, Jr, Bruce",
  journal   = "Icarus",
  publisher = "Elsevier BV",
  volume    =  186,
  number    =  2,
  pages     = "462--483",
  month     =  feb,
  year      =  2007,
  language  = "en"
}

\bio{}
\endbio

\section*{Appendix A. Derivations of $\tau_{\rm rxn}$, $\tau_{k}$, $\tau_{\rm coll}$, and $\tau_{\rm actv}$}

As mentioned in Sect.~\ref{sec:result_mole}, we focus on a bimolecular reaction, $\rm A + B \longrightarrow$ product(s).
At each stage of the vapor plume (i.e., under each temperature–pressure condition), we compare the two timescales that characterize the reaction, $\tau_{\rm rxn}$ and $\tau_{k}$.
The reaction-progress timescale, $\tau_{\rm rxn}$, is defined as the timescale of concentration decrease when expansion is neglected, whereas the reaction-rate decrease timescale, $\tau_{k}$, is defined as the the timescale of decrease in $k$ (or in the reaction rate) when reaction progress is neglected.

First, we derive the reaction-progress timescale, $\tau_{\rm rxn}$.
Let $t = t'$ be the moment when the reaction begins and the concentrations at $t = t'$ be denoted as $[\mathrm{A}](t')$ and $[\mathrm{B}](t')$. 
Thus,
\begin{align}
    \tau_{\rm rxn}&=\left|\frac{[\mathrm{A}]}{d[\mathrm{A}]/dt}\right|
    =\left|\frac{[\mathrm{A}](t')}{k[\mathrm{A}](t')}\right|
    =\frac{1}{k} \nonumber \\
    &=\left(\sigma \sqrt{\frac{8 k_{\mathrm{B}}T(t')}{\pi m_{\rm red}}}N_{\mathrm{A}}[\mathrm{B}](t') \exp \left(-\frac{E_{\rm a}}{RT(t')}\right) \right)^{-1}.
\label{eq:t_con1}
\end{align}
We note that $t = t'$ represents the moment when the system transitions to a new $T$--$P$ state and the value of $k$ is updated. 
Therefore, $t = t'$ may correspond to any point during the temporal evolution of the vapor plume, and does not necessarily coincide with the onset of plume formation.
Here, by approximating $[\mathrm{B}](t')$ by the total concentration of the vapor plume at $t=t'$ and applying the $T$--$P$ relation for adiabatic change ($\tilde{P} = \tilde{T}^{\,\gamma/(\gamma -1)}$),
\begin{align}
    \tau_{\rm rxn}
    &\simeq\left(\sigma \sqrt{\frac{8 k_{\mathrm{B}}T(t')}{\pi m_{\rm red}}}
    \frac{P(t')}{k_{\mathrm{B}}T(t')} 
    \exp \left(-\frac{E_{\rm a}}{RT(t')}\right) \right)^{-1}  \nonumber \\ 
    & \simeq \left(\sigma \sqrt{\frac{8 }{\pi m_{\rm red} k_{\mathrm{B}}}}
    P_0 T_0^{\frac{1}{2}} \tilde{T}(t')^{-\frac{\gamma}{\gamma-1}+\frac{1}{2}}
    \exp \left(-\frac{E_{\rm a}}{RT(t')}\right) \right)^{-1} \nonumber\\
    &\simeq 3.5 \times10^{-16} \, \mathrm{s}
    \left(\frac{\sigma}{0.27\, \rm nm^2 }\right)^{-1}
    \left(\frac{m_{\rm red}}{1.67\times 10^{-24}\, \rm g }\right)^{\frac{1}{2}}
    \left(\frac{P_0}{100\, \rm GPa}\right)^{-1}
    \left(\frac{T_0}{10^4\, \rm K}\right)^{\frac{1}{2}}
    \tilde{T}^{-\frac{\gamma}{\gamma-1}+\frac{1}{2}}
    \exp \left(\frac{E_{\rm a}}{RT}\right).
\label{eq:t_con2}
\end{align}
where $T_0$ and $P_0$ are the initial temperature and pressure of the impact vapor plume, and $\tilde{T}$ is $T/T_0$.

Next, we derive $\tau_k$, the timescale for the decrease in $k$.
We first consider the time derivative of the rate constant $k$ for the same reaction.
In the calculation of $\tau_k$, the reaction progress is neglected; therefore, the decrease in [B] due to the reaction progress is not taken into account.
Furthermore, as in the derivation of $\tau_{\rm rxn}$ above, $[\mathrm{B}]$ is approximated by the total concentration of the vapor plume.
Thus,
\begin{align}
    \frac{dk}{dt}
    &= \frac{\partial k}{\partial P}\frac{dP}{dt} + \frac{\partial k}{\partial T}\frac{dT}{dt} \nonumber\\
    &\simeq \frac{\partial }{\partial P}\left( \sigma \sqrt{\frac{8 k_{\mathrm{B}}T}{\pi m_{\rm red}}}\frac{P}{k_{\rm B}T} \exp \left(-\frac{E_{\rm a}}{RT}\right)\right) \frac{dP}{dt}
    +\frac{\partial}{\partial T}\left( \sigma \sqrt{\frac{8 k_{\mathrm{B}}T}{\pi m_{\rm red}}}\frac{P}{k_{\rm B}T} \exp \left(-\frac{E_{\rm a}}{RT}\right)\right) \frac{dT}{dt}\nonumber\\
    &\simeq kP^{-1}\frac{dP}{dt}+\left(-\frac{1}{2}kT^{-1}+\frac{E_{\rm a}}{RT^2}k \right)\frac{dT}{dt}.
\label{eq:dk_dt}
\end{align}
Using $\tau_k=|k/(dk/dt)|$ and rearranging \eqref{eq:dk_dt},
\begin{align}
    \frac{1}{\tau_k}
    &=\left|\frac{dP/dt}{P}\right|+ \left(-\frac{1}{2} +  \frac{E_{\rm a}}{RT}\right) \left|\frac{dT/dt}{T}\right|\nonumber\\
    &=\left(\frac{\gamma}{\gamma-1}-\frac{1}{2}\right) \left|\frac{dT/dt}{T}\right|  + \frac{E_{\rm a}}{RT}\left|\frac{dT/dt}{T}\right|\nonumber\\
    &=\frac{1}{\tau_{\rm coll}}+\frac{1}{\tau_{\rm actv}},
\label{eq:1/t_k}
\end{align}
where $\tau_{\rm coll}=\left(\frac{\gamma}{\gamma-1}-\frac{1}{2}\right)^{-1}\left|\frac{T}{dT/dt}\right|$ and $\tau_{\rm actv}=\frac{RT}{E_{\rm a}}  \left|\frac{T}{dT/dt}\right|$.
Since these terms stem from the time derivative of the collision frequency ($\sigma \sqrt{8 k_{\mathrm{B}}T/\pi m_{\rm red}}\, N_{\rm A}[B]$) and the reaction probability ($\exp (-E_{\rm a}/RT)$), respectively, $\tau_{\rm coll}$ and $\tau_{\rm actv}$ represent a timescale for the collision frequency to change and a timescale for the reaction probability to change.
Importantly, at the high temperature limit, $\tau_k$ converges to $\tau_{\rm coll}$, while at the low temperature limit, it converges to $\tau_{\rm actv}$.
From Eqs.\eqref{eq:1/t_k} and \eqref{eq:dT/dt}, $\tau_{k}$ is
\begin{align}
    \tau_{k}&=\left( \frac{\gamma}{\gamma-1}-\frac{1}{2} + \frac{E_{\rm a}}{RT} \right)^{-1} \left| \frac{T}{dT/dt} \right|\nonumber\\
    &=1.2 \times 10^{-10}\, \mathrm{s}\left( \frac{\gamma}{\gamma-1}-\frac{1}{2} + \frac{E_{\rm a}}{RT} \right)^{-1} 
    \frac{1}{\gamma -1} 
    \left( \frac{v_{\rm exp}}{14\, \rm km/s} \right)^{-1} 
    \left( \frac{r_{\rm imp}}{5\, \rm \mu m} \right) 
    \tilde{T}^{-\frac{1}{3(\gamma -1)}}.
\label{eq:t_k1}
\end{align}

\section*{Appendix B. Column density of ring atmosphere of impact-generated CO and \ce{CO^+} gases}

\citet{Farmer2007-me} analytically investigated the upper limit on the column density of \ce{O2} molecules in Saturn's ring atmosphere. They considered two atmospheric regimes: collisionally thin and collisionally thick, defined by $N_i\sigma_i<1$ and $N_i\sigma_i>1$, respectively, where $N_i$ is the column number density of species $i$ and $\sigma_i$ is its collision cross section. Adopting a collision cross section of $\sigma_i\sim10^{-15}\,\mathrm{cm^2}$ for \ce{O2}, the transition between the two regimes occurs at $N_i\sim10^{15}\,\mathrm{cm^{-2}}$.
\citet{Tseng2010-xc} investigated the spatial distributions and transport of ring-derived \ce{O2} and \ce{O2+} using Monte Carlo simulations and obtained a peak \ce{O2} column density of $\sim10^{13}\,\mathrm{cm^{-2}}$, well within the collisionally thin regime defined by \citet{Farmer2007-me}. We therefore adopt the collisionally thin approximation for the CO ring atmosphere as well. As shown below, the resulting CO column density is substantially lower than the threshold value of $\sim10^{15}\,\mathrm{cm^{-2}}$, confirming the validity of this assumption.

In the collisionally thin regime, the column density of species $i$ can be approximated as \citep{Farmer2007-me}
\begin{equation}
N_i=\dot{N}_{i,\mathrm{pro}}\tau_{i,\mathrm{loss}},
\end{equation}
where $\dot{N}_{i,\mathrm{pro}}$ is the production rate per unit area of species $i$ and $\tau_{i,\mathrm{loss}}$ is its characteristic loss timescale. The production rate is given by
\begin{equation}
\dot{N}_{i,\mathrm{pro}}
=\frac{F_{\mathrm{ring}} f_i N_\mathrm{A}}{m_i},
\end{equation}
where $F_{\mathrm{ring}}$ is the micrometeoroid mass flux onto Saturn's main rings, $f_i$ is the mass fraction of impact-produced species $i$ relative to the micrometeoroid mass, $N_\mathrm{A}$ is Avogadro's constant, and $m_i$ is the molar mass of species $i$.

We assume $f_{\mathrm{CO}}\sim f'_{\mathrm{C }}$, where $f'_{\mathrm{C}}$ is the carbon mass fraction of micrometeoroids, and adopt $f'_{\mathrm{C}}\simeq0.13$ based on the carbon mass fraction of IDPs \citep{Keller1994-gr}. Using the interplanetary mass flux into the Saturnian system, $F_\infty\simeq2.7\times10^{-17}\,\mathrm{g\, cm^{-2} s^{-1}}$, the gravitational focusing factor $f_g\simeq30$, and the probability that a micrometeoroid collides with a ring particle while crossing the ring plane, $P_{\mathrm{col}}\simeq1$ \citep{Kempf2023-xb}, the micrometeoroid mass flux onto the main rings is
\begin{equation}
F_{\mathrm{ring}}
\simeq f_gF_\infty P_{\mathrm{col}}
\simeq8.1\times10^{-16}\,\mathrm{g\,cm^{-2}s^{-1}}.
\end{equation}
The corresponding production rate of CO by micrometeoroid impacts is then
\begin{equation}
\dot{N}_{\mathrm{CO,pro}}
=\frac{F_{\mathrm{ring}}f_{\mathrm{CO}} N_\mathrm{A}}{m_{\mathrm{CO}}}
\sim2\times10^{6}\,
\mathrm{CO\,cm^{-2}s^{-1}}.
\end{equation}
This estimate suggests that the production rate of CO by micrometeoroid impacts is comparable to or smaller than that of \ce{O2} produced by photolysis, which is $>10^6\,\mathrm{O_2\,cm^{-2} s^{-1}}$ \citep{Johnson2006-aj}.

CO molecules are removed from the ring atmosphere primarily through radial diffusion and photochemical reactions. The diffusion timescale can be estimated as
\begin{equation}
\tau_{\mathrm{dif}}\sim\frac{(R/h)^2}{\Omega_K},
\end{equation}
where $R$ is the characteristic radial size of the rings ($\sim7\times10^9\,\mathrm{cm}$), $h$ is the characteristic step length of the random walk ($h\sim v_i/\Omega_K$; $v_i$ is a typical particle velocity of species $i$), and $\Omega_K$ is the Keplerian angular velocity \citep{Farmer2007-me}. Since the intermolecular collision timescale is much longer than the timescale for a molecule to return to the ring plane, ejected molecules are expected to follow ballistic trajectories from one ring-plane crossing to the next without significant collisions with other gas-phase molecules. 
After being released from the vapor plume and returning to the ring plane, CO molecules are expected to transfer most of their kinetic energy to the icy surfaces of ring particles on a very short timescale ($\lesssim 1\, \rm ps$) upon impact and subsequently be re-emitted from the surface \citep{Al-Halabi2003-kc}. As they repeatedly encounter the ring plane, transient adsorption onto and desorption from water-ice surfaces are expected to thermalize the CO molecules, such that their velocities eventually become characterized by the thermal velocity corresponding to the ring temperature, assumed here to be $100\,\mathrm{K}$. Given the desorption energy of CO from water ice, adsorbed CO is expected to thermally desorb rapidly from the ice surface ($\sim 1\, \rm{ns}$ at 100 K; \citealt{Minissale2022-hk}). We therefore neglect permanent loss of CO through adsorption onto water ice.
In this picture, a CO molecule experiences approximately $(R/h)^2\sim4000$ ring-plane crossings before being lost from the ring atmosphere. 
The diffusion timescale is then
\begin{equation}
\tau_{\mathrm{dif}}
\sim\frac{(R/h)^2}{\Omega_K}
\sim\frac{R^2\Omega_K}{v_{\mathrm{CO,th}}^2}
\sim3\times10^7\,\mathrm{s},
\end{equation}
where $v_{\mathrm{CO,th}}$ is the thermal velocity of CO molecules at 100 K.

Using the photodissociation and photoionization rates of CO under solar UV irradiation reported by \citet{Huebner1992-mj}, we estimate a photochemical loss timescale of $\tau_{\mathrm{pho}}\simeq7\times10^7\,\mathrm{s}$ at Saturn's orbital distance. The total loss timescale of CO is therefore
\begin{equation}
\tau_{\mathrm{CO}}
=\left(\tau_{\mathrm{dif}}^{-1}
+\tau_{\mathrm{pho}}^{-1}\right)^{-1}
\sim2\times10^7\,\mathrm{s}.
\end{equation}
The resulting CO column density above the main rings is
\begin{equation}
N_{\mathrm{CO}}
=\dot{N}_{\mathrm{CO,pro}}\tau_{\mathrm{CO}}
\sim10^{13} \,\mathrm{cm^{-2}}.
\end{equation}
This value is comparable to or up to two orders of magnitude smaller than the \ce{O2} column density of $\sim10^{13}$--$10^{15}\,\mathrm{cm^{-2}}$ estimated by \citet{Farmer2007-me}.

A fraction of the CO molecules in the ring atmosphere is expected to be photoionized. CO and \ce{O2} have similar photoionization timescales (both $\sim10^8,\mathrm{s}$; \citealt{Huebner1992-mj}), while \ce{CO+} and \ce{O2+} have similar masses and the same charge. The efficiency of \ce{CO+} production from CO and the subsequent dynamics of \ce{CO+} may therefore be broadly similar to those of the \ce{O2}-\ce{O2+} system. Accordingly, the relationship between the column density of neutral CO and the number density of \ce{CO+} may also be similar to that between \ce{O2} and \ce{O2+}.
Previous studies suggest that the \ce{O2} column density lies in the range of $10^{13}$--$10^{15},\mathrm{cm^{-2}}$ \citep{Johnson2006-aj, Farmer2007-me, Tseng2010-xc}, while Cassini observations measured an \ce{O2+} number density of approximately $1\,\mathrm{cm^{-3}}$ above the main rings \citep{Tokar2005-mv}. If the same scaling is applied to the estimated CO column density of $\sim10^{13},\mathrm{cm^{-2}}$, the corresponding \ce{CO+} number density in the same region would be approximately $0.01$--$1 \,\mathrm{cm^{-3}}$. Thus, the \ce{CO+} number density could be up to approximately two orders of magnitude lower than that of \ce{O2+}.


\end{document}